\documentclass[acmsmall,nonacm]{acmart}

\usepackage{amsmath}
\usepackage{booktabs}
\usepackage{float}
\usepackage{tikz}
\usepackage{xspace}
\usepackage[htt]{hyphenat}
\AtEndPreamble{\theoremstyle{acmdefinition}\newtheorem{remark}[theorem]{Remark}}
\usetikzlibrary{arrows.meta,positioning}
\AddToHook{cmd/hyxmp@parse@acmart/after}{\hypersetup{
  pdfpublisher={},pdfpublication={},pdfpubtype={},pdfvolumenum={},pdfissuenum={}}}

\newcommand{\system}{\textsf{authz-verify}\xspace}
\newcommand{\framework}{\textsc{4BAC}\xspace}
\newcommand{\Universe}{\mathcal{U}}
\newcommand{\Allow}{\textsc{Allow}\xspace}
\newcommand{\Deny}{\textsc{Deny}\xspace}

\begin{document}

\title{Four-Boundary Assurance for Authorization Compilation Across
  Data Platforms}

\author{Chunhui Shi}
\orcid{0009-0000-8242-893X}
\affiliation{\institution{Avitam Lab}\country{USA}}
\email{cshi@avitam.ai}
\renewcommand{\shortauthors}{Shi}

\begin{abstract}
Compiling one reviewed authorization policy into several data platforms is not
one correctness problem.  A compiler can mistranslate the policy, its target
model can omit product behavior, the running product can disagree with that
model, and correct installed state can later decay.  We present Four-Boundary
Assurance for Authorization Compilation (\framework), an architecture that compares
one finite table of intended decisions with the admitted source semantics, an
executable target model, the identified running evaluator, and canonical
deployed state over time.  The Rust text-to-AST parser remains trusted; the
mechanized compilation claim begins at the admitted Cedar AST.

Our implementation, \system, instantiates this architecture for scoped
profiles of Apache Ranger, PostgreSQL, OSS Unity Catalog, Snowflake, and
managed Databricks.  The carrier
fragment is deliberately narrow, not representative of Cedar in general: its
condition-free table-grant fragment admits none of 226 CedarBench scenarios.
Lean-verified validators cover
structural lowering and extensional grant closure, with a typed row-policy
extension; restrictions and unsupported access paths are explicit profile
boundaries rather than silently approximated.

Primary production evidence includes 122{,}880 Ranger requests and pinned,
diagnostic PostgreSQL and Unity Catalog fixtures.  Snowflake and managed
Databricks remain separately labeled development evidence because their
evaluators cannot be pinned.  The primary fault study rejects 157/157 registered
corrupted artifacts; a development re-analysis confirms rejection of its 93/93
decision-changing subset and quantifies the conservative rejection of
decision-preserving artifacts.  Measured authorization-state decay is detected
and repaired, including a change invisible to request testing.  These results
show why proof, evaluator differential, and canonical state comparison are
complementary, while leaving broader policies and production-scale grant estates
outside the claim.
\end{abstract}


\maketitle

\section{Introduction}\label{sec:intro}

Data-platform authorization state changes even when policy intent does not.
Routine table replacement can silently drop grants, while ownership,
\texttt{PUBLIC}, role edges, and future-grant rules can silently add access.
Teams that author one policy for several platforms must therefore translate
the policy into distinct native mechanisms and keep those mechanisms aligned
after deployment.  Ranger evaluates ordered allow and deny policies inside a
service~\cite{apacheranger}; PostgreSQL combines roles, memberships,
privileges, and ownership~\cite{postgresql16privileges}; Unity Catalog and
Snowflake add inherited securables, prerequisites, and platform-specific query
paths~\cite{unitycatalogprivileges,snowflakeaccess}; managed Databricks also
combines account roles, OAuth activation, and Unity Catalog grants
~\cite{databricksoauthroles}.

The central question is whether each installed target returns the source
policy's decision.  A group permit combined with a contractor forbid
illustrates why syntax is insufficient.  Cedar resolves the conflict by
forbid-overrides-permit~\cite{cutler2024cedar}.  Ranger can retain that
structure, but a table-grant system has no negative grant; it must enumerate
the allowed users and grant only to them.  Even a correct closure is defeated
by authority outside the emitted plan.  Successful compilation and successful
installation are therefore neither necessary nor sufficient evidence of
decision preservation.

The four checks in this paper each have established parents.  Source-to-target
validation instantiates verified compilation and translation validation
~\cite{pnueli1998translation,necula2000translation,leroy2009compcert}; running
products are compared by differential testing~\cite{mckeeman1998differential};
and installed state is compared and reconciled as in configuration and network
analysis~\cite{burgess1998computer,fogel2015network}.  Our contribution is not
to rename these techniques.  It is to use one decision contract as their shared
reference and to treat later installed-state preservation as a first-class
obligation.  This composition keeps each boundary independently falsifiable:
a proof cannot validate an incomplete model, and a request test cannot observe
unexercised state.

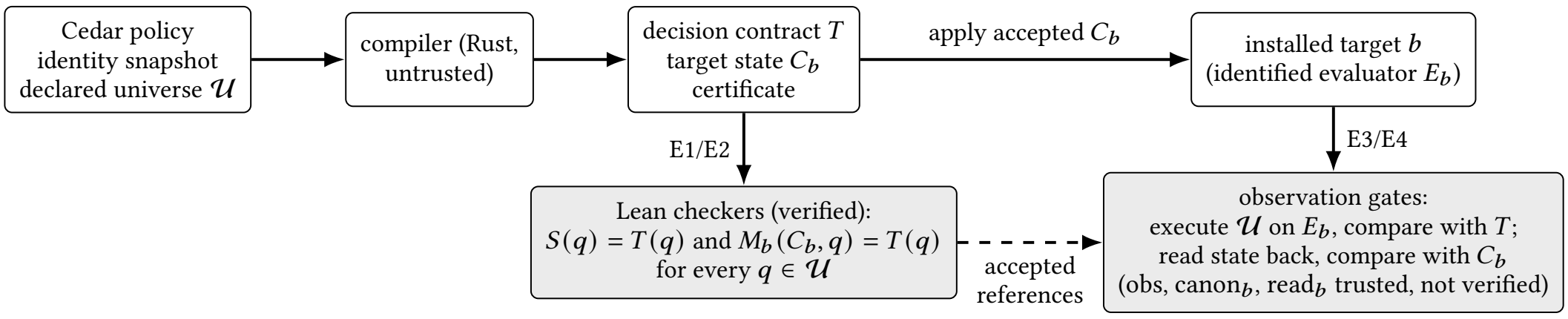
\begin{figure*}[t]
\centering
\resizebox{\textwidth}{!}{%
\begin{tikzpicture}[
  font=\scriptsize,
  box/.style={draw,rounded corners=2pt,align=center,inner sep=4pt,
              minimum height=9mm},
  gate/.style={box,fill=black!8},
  flow/.style={-{Latex[length=2mm]},thick},
  node distance=7mm and 9mm]
  \node[box] (input) {Cedar policy\\identity snapshot\\declared universe $\Universe$};
  \node[box,right=of input] (compiler) {compiler (Rust,\\untrusted)};
  \node[box,right=of compiler] (artifacts) {decision contract $T$\\target state $C_b$\\certificate};
  \node[gate,below=of artifacts] (checkers) {Lean checkers (verified):\\$S(q)=T(q)$ and $M_b(C_b,q)=T(q)$\\for every $q\in\Universe$};
  \node[gate,right=14mm of checkers] (obs) {observation gates:\\execute $\Universe$ on $E_b$, compare with $T$;\\read state back, compare with $C_b$\\{\scriptsize($\mathrm{obs}$, $\mathrm{canon}_b$, $\mathrm{read}_b$ trusted, not verified)}};
  \node[box] (target) at (obs |- artifacts) {installed target $b$\\(identified evaluator $E_b$)};
  \draw[flow] (input) -- (compiler);
  \draw[flow] (compiler) -- (artifacts);
  \draw[flow] (artifacts) -- node[left] {E1/E2} (checkers);
  \draw[flow] (artifacts) -- node[above] {apply accepted $C_b$} (target);
  \draw[flow] (target) -- node[right] {E3/E4} (obs);
  \draw[flow,dashed] (checkers) -- node[below,align=center] {accepted\\references} (obs);
\end{tikzpicture}}
\caption{One compilation of \system for target $b$. The Lean checkers accept
or reject the emitted artifacts (E1/E2).  Apply installs accepted state; a
separate observation phase executes requests (E3) and reads state back (E4),
both immediately after apply and on every later scan.}
\Description{A pipeline diagram. Cedar policy, identity snapshot, and a
declared universe enter an untrusted Rust compiler, which emits a decision
contract, target state, and certificate. Lean checkers verify source and
target-model equalities. The accepted state is applied to the installed
target, where observation gates execute requests and read state back,
comparing both against the same contract and plan.}
\label{fig:pipeline}
\end{figure*}

\framework implements that composition around a finite decision contract.  The
contract assigns \Allow or \Deny to every request in a declared universe.
The first two boundaries compare the contract with the admitted Cedar AST and
an executable target model; checker acceptance establishes those relations.
The other two execute the identified product and read its authorization state;
they are empirical observations limited to the requests executed and fields
read back.  Figure~\ref{fig:pipeline} shows the trust boundary.

Our implementation of \framework, \system, uses two lowering shapes.  Ranger
preserves policy structure.  The
four grant targets---PostgreSQL, Unity Catalog, Snowflake, and managed
Databricks---materialize the allowed closure.  For exact-action static
certificates, Lean~\cite{demoura2021lean} checkers begin at the admitted Cedar
AST, re-derive the contract, and validate target-model equality subject to an
explicit request/entity correspondence.  A typed conditional band extends the
same organization to PostgreSQL row security, Snowflake row access policies,
and Ranger row filters.

The architecture is demonstrated on a deliberately minimal carrier fragment,
not on broad external Cedar workloads.  The current \emph{static band},
condition-free rules with exact principal, action, and resource scopes that
lower to table grants or Ranger policies, admits none of 226 CedarBench
scenarios and only two of Cedar's thirty hand-written corpus policies.  A deterministic lexical extension analysis finds that typed
conditions and action sets alone still admit 0/226 because the scenarios retain
type-wide principal or resource scopes.  If exact scope is separately relaxed,
24/226 enter a condition/action candidate pool, with a 55/226 ceiling imposed
by action vocabulary.  These figures answer the fragment-trajectory question,
but they do not show that a scenario can be migrated or enforced by a
particular target.  The
restriction classification in Table~\ref{tab:restriction-classification}
separates architectural limits from implementation debt.

The evaluation keeps proof, pinned primary runs, and non-pinnable development
runs distinct.  Ranger executes 122{,}880 generated requests; the primary
PostgreSQL and OSS Unity Catalog fixtures execute eight and four decisions.
Snowflake and managed-Databricks runs remain development evidence.  The primary
fault study rejects 157/157 corrupted artifacts; its development re-analysis
classifies 93 as decision-changing and 37/72 frozen decision-preserving
artifacts as conservatively rejected (37/151 with added development controls).
Production requests alone expose 42/117 translation faults, rising to 56/117
with a wider probe.  The lifecycle study detects and repairs six primary and
three development vectors, including an ownership change visible only in state.

\subsection*{Contributions}
\begin{enumerate}
  \item We formulate an assurance architecture in which one finite decision
    contract links four independently falsifiable boundaries and makes
    post-deployment preservation a first-class obligation.
  \item We implement Lean-verified validators for five admitted target
    profiles and two different compilation shapes.  The static v2 theorems
    compose admitted Cedar AST normalization with target evaluation; three
    conditional theorems additionally quantify over all row valuations.
  \item We measure why the boundaries are non-substitutable and what their
    conservatism costs.  The fault study reports artifact and decision
    criteria; the lifecycle study includes decision-changing decay and a
    state-only witness.
  \item We locate, rather than generalize beyond, the admitted fragment using
    pinned Cedar corpora, 393 public infrastructure declarations, and a
    reproducible extension-coverage estimate.  We release 165 mutation cases
    and a fourteen-vector decay registry, five vectors still untested.
\end{enumerate}

The paper proceeds in dependency order: Sections~\ref{sec:problem}--\ref{sec:decay}
define, implement, and specialize the four boundaries; Section~\ref{sec:eval}
tests them; and Sections~\ref{sec:related}--\ref{sec:limitations} position and
bound the result.  Table~\ref{tab:glossary} fixes the paper-specific terms.

\begin{table}[t]
\caption{Paper-specific terms used throughout the manuscript.}
\label{tab:glossary}
\centering
\small
\begin{tabular}{@{}p{0.23\columnwidth}p{0.70\columnwidth}@{}}
\toprule
Term & Meaning \\
\midrule
Decision contract & One finite table assigning an authorization result to
every request in the declared universe. \\
Boundary & One comparison between the contract and source semantics, a target
model, a running evaluator, or installed state. \\
Target profile & The actions, configuration premises, observed access paths,
and evaluator identity covered for one backend. \\
Static / conditional band & The two admitted source sublanguages: static rules
are condition-free with exact scopes and lower to table grants or Ranger
policies; conditional rules add one typed row predicate. \\
Evidence class & \emph{Primary} is frozen and clean-revision evidence against a
pinnable evaluator; \emph{development} covers evolving analyses or non-pinnable
services; \emph{offline} executes no target. \\
\bottomrule
\end{tabular}
\end{table}

\section{Problem Definition}\label{sec:problem}

\subsection{Source fragment and declared universe}

The source language is deliberately narrower than Cedar as a whole.  In the
\emph{static band}, a rule has permit or forbid effect, an exact user, group,
or role subject, one exact action, and one exact resource.  Default deny and
forbid-overrides-permit retain their Cedar meaning.  Unsupported conditions,
wildcards, or unresolved bindings reject the policy set at compilation; they
are never approximated.  The \emph{conditional band}
(Section~\ref{sec:conditional}) adds a typed row-predicate language.  A v2
static certificate carries the admitted Cedar AST and declarative bindings,
from which the checker computes a normalized rule representation.  The Rust
text-to-AST parser is hash-bound but remains outside the proof.

A compilation is always relative to a declared universe
\[
  \Universe \;=\; U \times A \times R,
\]
where $U$, $A$, and $R$ come from a pinned identity snapshot, an action map,
and the declared resources.  A request outside $\Universe$ is outside every
claim.  The compiler evaluates the source policy for each $q\in\Universe$ and
emits a decision contract $T$ containing exactly one \Allow or \Deny row per
request.  The checker later re-derives these rows without calling either the
Rust compiler or the production Cedar engine.

Table~\ref{tab:restriction-classification} classifies the fragment's main
restrictions.  The four-boundary organization does not require exact Cedar
scopes, one action per rule, or condition-free policies.  Those restrictions
belong to the current carrier implementation.  Extensional grant closure does,
however, require a finite universe and a pinned identity interpretation; a
symbolic contract or a runtime policy decision point would change that
operating model and the strength of E3.

\begin{table*}[t]
\caption{Admission restrictions: architectural requirements versus current
engineering debt. ``Target limit'' means that some products lack an
enforcement point for the broader construct even if the architecture can
represent it.}
\label{tab:restriction-classification}
\centering
\small
\begin{tabular}{@{}p{0.20\textwidth}p{0.15\textwidth}p{0.54\textwidth}@{}}
\toprule
Restriction & Classification & Consequence and extension path \\
\midrule
Finite declared request universe & Architectural for the submitted
extensional contract & Makes E1--E3 exhaustive.  The symbolic successor removes
per-request storage but would replace exhaustive E3 with structural probes. \\
Pinned grant-target memberships & Architectural for extensional grants & A
membership change requires recompilation.  Ranger can defer group resolution
to its runtime evaluator; snapshot-token support is future work. \\
Exact principal and resource scopes & Engineering debt, plus target limits &
Symbolic cover rows can represent recursive resource scopes. Type-wide or
future-principal intent needs a symbolic or runtime target and corresponding
read-back. \\
One exact action per v2 static rule & Engineering debt & Explicit finite action
sets can be split, but currently emit the weaker v1 certificate with a required
warning because the upstream composition theorem covers exact actions only. \\
No conditions in the static band & Engineering debt, plus target limits & The
typed conditional band covers row predicates. Request-context conditions need
a target session input or an in-path decision point; application verbs cannot
be enforced by a data platform merely by extending Cedar parsing. \\
Role-free symbolic successor & Proof debt only & This restriction belongs to
the development symbolic theorem, not to the submitted extensional v2 path. \\
Profile-specific excluded access paths & Target/model boundary & An excluded
path must be proved absent or added to the model and canonical read-back before
the target profile can claim it. \\
\bottomrule
\end{tabular}
\end{table*}

Table~\ref{tab:worked-example} follows the shared fixture through the two
lowering shapes.  Alice and the contractor belong to \texttt{analysts}; the
source permits that group to select \texttt{sales/orders} and forbids the
contractor.  The resulting four-row contract is identical for all five target
checkers.  Ranger retains a group permit and a user forbid, whereas a
grant-only target emits authority only for Alice.  The example also shows why
the contract, rather than either target representation, is the stable object
of comparison.

\begin{table}[H]
\caption{Worked shared-SELECT contract.  ``Grant materialized'' denotes the
extensional grant-target result, not a platform-independent DDL statement.}
\label{tab:worked-example}
\centering
\small
\begin{tabular}{@{}llll@{}}
\toprule
User & Identity fact & $T(q)$ & Grant materialized \\
\midrule
alice & member of analysts & \Allow & yes \\
bob & no membership & \Deny & no \\
contractor & member; explicit forbid & \Deny & no \\
outsider & no membership & \Deny & no \\
\bottomrule
\end{tabular}
\end{table}

Pinned membership is therefore a premise of every grant-target result.  A
membership change is outside E1--E4 until the snapshot is refreshed and the
contract is recompiled.  Ranger differs because its generated policy names the
group and the evaluator resolves membership at request time.  \system ships no
scheduler, so the interval between identity change and recompilation is an
operator-controlled exposure window (Section~\ref{sec:limitations}).
A snapshot token could expose stale evidence, but preventing stale enforcement
requires a token-aware native mechanism or runtime policy decision point.

\subsection{\framework: four checked boundaries}

Let $S$ be the executable Lean semantics of the admitted source AST, let
$C_b$ be the authorization state generated for target
$b$, let $M_b$ be the executable Lean model of target $b$'s decision
procedure, and let $E_b$ be the installed target's identified evaluator,
meaning the exact evaluator artifact or service build named in the result.
The pipeline checks four equalities:
\begin{align}
  &\forall q\in\Universe.\quad S(q)=T(q)
    \tag{E1}\label{eq:source}\\
  &\forall q\in\Universe.\quad M_b(C_b,q)=T(q)
    \tag{E2}\label{eq:model}\\
  &\forall q\in\Universe.\quad \mathrm{obs}(E_b(C_b,q))=T(q)
    \tag{E3}\label{eq:prod}\\
  &\phantom{\forall q\in\Universe.\quad}
    \mathrm{canon}_b(\mathrm{read}_b())=C_b
    \tag{E4}\label{eq:state}
\end{align}
These equalities define \framework. The first two are theorems about
checkers. For static certificates, \ref{eq:source} follows from checked
normalization of the upstream Cedar AST and re-derivation of every contract
row; for the conditional band it begins at the typed predicate
representation. Equation~\ref{eq:model} is established by one checker and
one preservation theorem per target. Together they give
$S(q)=M_b(C_b,q)$ on all of $\Universe$ whenever the applicable checkers
accept and the declared request/entity correspondence holds. The last two are
observations, not theorems. \ref{eq:prod} compares the decision of the
identified evaluator for every declared request; \ref{eq:state} compares a
canonical read-back of the installed authorization state with the accepted
plan, at apply time and on every later scan. A conditional-band request
resolves to \Allow, \Deny, or a canonical row predicate, and
\ref{eq:source} and \ref{eq:model} are then quantified over every row
valuation as well.

The relation checked at every boundary is equality of decisions, not a
one-sided containment.  A deny-preferring one-sided order would prevent over-grants at the cost of
permitting silent under-grants and therefore availability loss.  The reviewed
contract treats either direction as an error: if a target cannot express an
exact conditional predicate, compilation rejects it rather than narrowing it.

\subsection{Why the four boundaries are non-substitutable}

Each equality guards a failure the others cannot see. \ref{eq:source}
makes a compiler-recorded wrong decision visible by re-deriving every row;
\ref{eq:model} catches target-state mistranslation. \ref{eq:prod} alone
observes the identified evaluator and is bounded by its executed requests;
\ref{eq:state} alone observes installed state and can catch changes that those
requests do not reveal. Later scans repeat the last two checks. The fault study
(Section~\ref{sec:eval-faults}) measures this division of labor.

\subsection{Threat model and trusted base}

The checkers reject missing, duplicate, or altered contract rows and target
state with missing or additional authority relative to the contract. The
request tests reveal disagreement between the contract and the named
evaluator; read-back reveals post-validation changes to named state fields.
The mechanized claims trust the Lean kernel, compiler/runtime, JSON decoders,
formal semantics, and explicit request/entity correspondence; Ranger's
\texttt{partial def} wildcard matchers are executable but opaque to proof.
The empirical claims trust the harness, authenticated responses, hashes, and
the unverified $\mathrm{obs}$, $\mathrm{canon}_b$, and $\mathrm{read}_b$
functions. Their fidelity bounds E3/E4, as the measured Unity Catalog
credential mismatch and X8-D1 read-back defect illustrate
(Sections~\ref{sec:targets} and~\ref{sec:limitations}). Exact-action v2
certificates begin at the admitted Cedar AST; v1 certificates begin at
normalized rules. Text parsing, conditional-predicate extraction, and whether
the reviewed policy expresses organizational intent remain outside the claim.

The drift claim is actor-scoped to effects visible in the declared differential
or canonical fields. An administrator who deceives read-back, uses an excluded
access path, or acts outside $\Universe$ violates a premise; examples include
Ranger \texttt{delegate-admin}, database superusers, and managed-service account
administrators. The measured PostgreSQL escapes instantiate this boundary, not
a fully informed insider threat.

\section{Compilation and Checking}\label{sec:method}

\subsection{Fail-closed compilation}

The compiler reads the Cedar schema and policy text, a versioned identity
snapshot listing users, groups, roles, and memberships, resource bindings,
and an action-to-privilege map. It validates the policy against the schema,
rejects every construct outside the admitted band, and constructs
$\Universe$ from the declared users, actions, and resources. For each
request it calls Cedar's production engine and records the decision in $T$;
an evaluation error aborts the compilation rather than defaulting. The
compiler then emits the admitted source AST and normalization bindings, the
restricted representation, $C_b$, and a hash-bound certificate for the
checkers. Explicit action-set policies retain the replayable v1
normalized-rule claim but carry a CLI and certificate warning that they cannot
invoke the upstream theorem. Unsupported Cedar never lowers approximately.

\subsection{Source re-derivation}

For v2, the contract checker re-runs the Lean normalizer on the carried Cedar
AST and bindings, requires the resulting rules to match, and re-derives exactly
one decision for every triple in $U\times A\times R$. It rejects duplicates,
unknown entities, and any decision difference without calling the Rust
compiler or production Cedar engine. The resulting theorem is stated once as
Theorem~\ref{thm:closure}; its checked acceptance premise is separate from the
assumed request/entity correspondence and pinned membership.

\subsection{Two lowering shapes}

\paragraph{Structure-preserving lowering (Ranger)}
Ranger separates two deny mechanisms: within a matched policy, deny
items take precedence over allow items (modulo deny exceptions), while
a separate per-policy priority field reorders whole policies, so an
override-priority allow defeats a normal-priority deny. Both orders are
mechanized in the target model's priority transition, and the compiler
exploits the second deliberately: generated permits carry normal
priority and generated forbids carry override priority, which restores
Cedar's forbid-overrides-permit rule under Ranger's evaluation order.
With that ordering fixed, admitted Cedar rules lower to Ranger policies
rule for rule. The composition theorem discharges its source
correspondence for the condition-free fragment; policies carrying
registered typed conditions are checked as certificates and invoke the
generalized correspondence form instead. The Ranger
checker accepts a concrete policy bundle only when its fields match the
formal model, and the composition theorem
(\texttt{normalized\_source\_to\_\allowbreak concrete\_\allowbreak
ranger\_\allowbreak preserves}) connects the
upstream Cedar Lean semantics on admitted policies, through a proved
normalization, to the Lean Ranger engine's decision on the checked bundle.
Ranger features that are not Boolean access decisions, such as data masks,
row filters, audit selection, tags, and zones, are validated by their own
typed contracts.

\paragraph{Grant closure (PostgreSQL, Unity Catalog, Snowflake, managed Databricks)}
A grant-only target cannot represent a forbid among its object grants, so
for the table-granularity static band the compiler lowers the contract
extensionally: for each resource--privilege pair it derives the
set of users the contract allows and generates namespaced roles,
memberships, grants, and target prerequisites (Table~\ref{tab:grant-deltas}).
The shared grant checker rejects grants to unknown users and grants whose
resource--privilege pair the contract never allows, and requires grant
evaluation to reproduce every contract row. Its composition theorem connects
the checked Cedar AST normalization to this generic grant equality; the
per-target theorems extend the equality to each formal target model, including
its prerequisites. Generated names carry a managed prefix for read-back.

\subsection{Production differential}

Model agreement is not product agreement, a distinction Cedar's own
verification-guided development draws between its Lean model and its Rust
engine~\cite{disselkoen2024vgd}. For every declared request, a target
adapter constructs the corresponding native request, executes it against
the identified evaluator, and fails on any disagreement with $T$ or any
indeterminate outcome. The native request is a Ranger policy-engine call, a
SQL query under a non-owner login role, a Spark query, a Snowflake session
query, or a Databricks SQL-warehouse query under a freshly minted assumed-role
OAuth token, depending on the target. Evaluator identity is part of the
result: pinned artifact/container/client identities for local targets and
account/workspace, service-version, configuration, and date bindings for the
two managed evaluators, which cannot be pinned.

\subsection{Deployment, read-back, and scans}

Apply installs the accepted plan and immediately re-reads the profile-specific
state in a canonical principal--object form (Table~\ref{tab:profiles}).
Deployment succeeds only when read-back equals the plan.
Reconciliation is closed over managed state: it computes set differences,
removes unexpected managed objects and grants, replays missing ones, and
requires a second read-back to match exactly. Reapplying an accepted plan
must change nothing; this is the convergence discipline of configuration
management~\cite{burgess1998computer}, applied to authorization state with a
decision contract rather than a resource specification as the fixed point.
Later scans repeat \ref{eq:prod} and \ref{eq:state};
this is the mechanism that detects both drift, meaning out-of-band edits,
and decay, meaning lifecycle loss.

\providecommand{\Mrgr}{M_{\mathrm{Rgr}}}
\providecommand{\Mpg}{M_{\mathrm{PG}}}
\providecommand{\srcS}{S}
\providecommand{\ruleS}{\widehat{S}}
\providecommand{\bnfeq}{\mathrel{{:}{:}{=}}}
\providecommand{\sem}[1]{[\![#1]\!]}

\section{Formal Definitions and Theorem Statements}\label{sec:formal}

This section states the mechanized claims: the admitted source fragment,
two representative target models (the other three grant models are deltas,
Table~\ref{tab:grant-deltas}), the six theorems the paper names, and the
composite corollaries on the grant path.  Every statement renders a Lean
artifact; Table~\ref{tab:theorem-map} maps statements to source locations.
We write $\srcS$ for the upstream Cedar Lean semantics on the admitted AST
(\Allow{} iff some permit is satisfied and no forbid is), $\ruleS$ for the
executable semantics of normalized rules, and $T$, $C_b$, $M_b$,
$\Universe$ as in Section~\ref{sec:problem}.  Figure~\ref{fig:worked-example}
traces one compilation of the Ranger fixture \texttt{examples/hdfs} through
every check named below; it is a different fixture from the shared four-row
contract of Table~\ref{tab:worked-example}.

\subsection{The admitted static fragment}\label{sec:formal-fragment}

\begin{definition}[Admitted static fragment and normalized rules]
\label{def:fragment}
Fix declarative bindings $\beta$ consisting of three finite tables: a
principal-kind table $\kappa_P$ mapping Cedar entity types to
$\{\mathrm{user},\mathrm{group},\mathrm{role}\}$, an action table $\kappa_A$
mapping action UIDs to target action names, and a resource table $\kappa_R$
mapping resource UIDs to canonical resource paths (non-empty lists of
\emph{(field, value)} pairs in the target service-definition order).  The
admitted policy grammar is
\[
\begin{array}{r@{\;}c@{\;}l}
  \mathit{pol} & \bnfeq & \mathit{eff}\;(\,\mathit{pscope},\;
     \mathit{ascope},\; \mathit{rscope}\,)\;\mathit{conds}\\
  \mathit{eff} & \bnfeq & \texttt{permit} \mid \texttt{forbid}\\
  \mathit{pscope} & \bnfeq &
     \texttt{principal==}\,u \mid \texttt{principal in}\,g
     \mid \texttt{principal in}\,r\\
  \mathit{ascope} & \bnfeq & \texttt{action==}\,a\\
  \mathit{rscope} & \bnfeq & \texttt{resource==}\,p
     \mid \texttt{resource in}\,p\\
  \mathit{conds} & \bnfeq & \varepsilon \mid
     \text{registered typed context conditions}
\end{array}
\]
where $u$, $g$, $r$ are entity UIDs whose types $\kappa_P$ maps to user,
group, and role respectively, $a \in \mathrm{dom}\,\kappa_A$, and
$p \in \mathrm{dom}\,\kappa_R$.  A policy is \emph{admitted} exactly when
the proved normalizer succeeds on it,
$\mathrm{normalize}_\beta(\mathit{pol}) = \mathrm{some}\;\rho$: the scopes
have one of the forms above, the bindings resolve to non-empty names, and
every condition either is erased as a checked static tautology or
normalizes under the registered typed-condition adapter.  Any other
shape---\texttt{principal is}, action sets, unbound UIDs, unregistered
conditions---rejects the whole policy set.  The result is a
\emph{normalized rule}
$\rho = \langle e, \sigma, a, \vec{r}, \mathit{rec}, \vec{\kappa}\rangle$:
effect, subject
$\sigma \in \{\mathrm{user}(n), \mathrm{group}(n), \mathrm{role}(n)\}$,
action name, resource path, recursion flag ($\texttt{resource in}$), and
typed conditions.  A rule \emph{matches} a request
$q = (\mathit{user}, \mathit{groups}, \mathit{roles}, \mathit{action},
\mathit{resource}, \mathit{ctx})$ when the subject applies (name equality,
group membership, or role membership), $a = q.\mathit{action}$, the
resource path equals $q.\mathit{resource}$ (or, if $\mathit{rec}$, is a
canonical prefix of it), and every condition holds on $q.\mathit{ctx}$.
The normalized-rule semantics is Cedar's skeleton:
\[
  \ruleS(\mathrm{P}, q) \;=\;
  \neg\bigl(\exists \rho \in \mathrm{P}.\;
     e_\rho = \texttt{forbid} \wedge \mathrm{match}(\rho, q)\bigr)
  \wedge
  \bigl(\exists \rho \in \mathrm{P}.\;
     e_\rho = \texttt{permit} \wedge \mathrm{match}(\rho, q)\bigr),
\]
default deny with forbid overriding permit.  The static grant band imposes
two further admission conditions per rule, checked by the contract checker:
$\vec{\kappa} = \varepsilon$ and $\mathit{rec} = \mathsf{false}$, with
$a$ and $\vec{r}$ drawn from the declared universe.
\end{definition}

\subsection{Two target models}\label{sec:formal-models}

\begin{definition}[$\Mrgr$: the concrete Ranger model]\label{def:mranger}
$\Mrgr$ is the executable transcription of Ranger's resource-policy ACCESS
evaluation.  Its decision function is
\[
  \mathtt{evalEngine} : \mathrm{ServiceDef} \times
    \mathrm{List\,Policy} \times \mathrm{Request} \times
    \mathrm{Bool}_{\mathit{fallback}} \to \mathrm{Result},
\]
where a $\mathrm{Result}$ carries $\mathit{isAllowed}$,
$\mathit{isAccessDetermined}$, the audit flags, and the deciding policy's
id and priority; the decision is $\mathit{isAllowed}$.  Evaluation is a
left fold over the policy store in Ranger's order: descending
$\mathit{policyPriority}$; at equal priority, deny-bearing policies (a
non-empty deny-item list or $\mathit{isDenyAllElse}$) before allow-only
policies; the residual tie-break is ascending id, kept as an explicit
differential-testing boundary.  Each step first applies the \emph{priority
transition}: a standing allow produced at strictly higher priority becomes
final before a lower-priority policy can replace it with a deny.  A policy
acts only if enabled, time-applicable, and resource-matched under the
service-definition matchers (wildcard and path matchers, implied grants,
case-insensitive access names); within it, audit selection is resolved
first, then \emph{deny items are consulted before allow items}, each with
its own exception list---the first matching item wins, and any matching
exception item cancels it entirely---and $\mathit{isDenyAllElse}$ turns an
otherwise unmatched policy into a catch-all deny.  An allow from a policy
with no deny side is immediately final.  After the fold, an undetermined
non-allow becomes a determined deny unless $\mathit{fallbackSupported}$ is
set (the HDFS/YARN behavior of deferring to native ACLs); every certified
profile pins $\mathit{fallbackSupported} = \mathsf{false}$.  Tag policies,
security zones, role/group enrichment, and superuser pre-authorization are
modeled by separate entry points with their own typed contracts, outside
the composition theorem below.
\end{definition}

\begin{definition}[$\Mpg$: the PostgreSQL grant-closure model]
\label{def:mpostgres}
The compiled state $C_{\mathrm{PG}}$ is a list of namespaced
\texttt{NOLOGIN} roles, each carrying a database, schema, table, securable,
exactly one table privilege, a member list, and two prerequisite flags
(\texttt{CONNECT} on the database, \texttt{USAGE} on the schema).  The
decision function is
\begin{align*}
  \Mpg(C_{\mathrm{PG}}, \mathit{priv}, \mathit{sec}, \mathit{user})
  \;=\;
  \exists \varrho \in C_{\mathrm{PG}}.\;
    & \varrho.\mathit{privilege} = \mathit{priv} \wedge
      \varrho.\mathit{securable} = \mathit{sec} \wedge
      \mathit{user} \in \varrho.\mathit{members}\\
    & \wedge\; \varrho.\mathit{canConnect}
      \wedge \varrho.\mathit{canUseSchema}.
\end{align*}
The PostgreSQL checker additionally requires every role to be
\texttt{av\_pg\_}-prefixed and to correspond to exactly one plan grant with
an identical member list (a bijection between grants and roles), so the
model state is exactly the namespaced closure.  $\Mpg$ is deliberately a
closed-state model: ownership, superuser, \texttt{PUBLIC}, and
default-privilege access paths are not modeled but are \emph{excluded
conditions} that the canonical read-back asserts absent
(Table~\ref{tab:profiles}); the model's fidelity claim is scoped by that
premise.  The other three grant models share this shape and differ only in
their grantee object and prerequisite conjunction
(Table~\ref{tab:grant-deltas}).
\end{definition}

\begin{table}[t]
\caption{Grant-closure target models as deltas from $\Mpg$
(Definition~\ref{def:mpostgres}).  Each model is
$\exists\,\text{assignment}$ with the listed conjuncts; each checker also
enforces a bijection between plan grants and native carrier objects.}
\label{tab:grant-deltas}
\centering
\footnotesize
\setlength{\tabcolsep}{4pt}
\begin{tabular}{@{}p{0.16\columnwidth}p{0.2\columnwidth}p{0.34\columnwidth}p{0.18\columnwidth}@{}}
\toprule
Target & Carrier object & Prerequisite conjuncts & Profile constraint \\
\midrule
PostgreSQL
  & \texttt{NOLOGIN} role \texttt{av\_pg\_*}
  & \texttt{CONNECT} database; \texttt{USAGE} schema
  & one privilege per role \\
Unity Catalog
  & privilege assignment
  & \texttt{USE CATALOG}; \texttt{USE SCHEMA}; attested read-only data path
  & \texttt{SELECT} only \\
Snowflake
  & account role \texttt{AV\_SF\_*}
  & database, schema, and warehouse \texttt{USAGE}; deterministic
    source-to-target user mapping; \texttt{USE SECONDARY ROLES ALL}
  & \texttt{UPDATE} requires \texttt{SELECT} on the same table \\
Managed Databricks
  & account group \texttt{AV\_MDB\_*} (= RBAC role)
  & \texttt{USE CATALOG}; \texttt{USE SCHEMA}; workspace assignment; exact
    direct-Assumer set; OAuth M2M \texttt{assume\_group} activation
    replacing ambient permissions
  & \texttt{SELECT} only \\
\bottomrule
\end{tabular}
\end{table}

\subsection{The six theorems}\label{sec:formal-theorems}

The request/entity correspondence that Theorems~\ref{thm:ranger}
and~\ref{thm:closure} consume deserves an honest rendering, because its
granularity differs between the two lowering shapes.

\begin{definition}[Rule-satisfaction correspondence]\label{def:correspondence}
A Cedar request/entities pair $(r,\mathcal{E})$ and a normalized request
$q$ satisfy the correspondence for bindings $\beta$, written
$(r,\mathcal{E}) \approx_\beta q$, when \emph{for every} policy
$\mathit{pol}$ and rule $\rho$ with
$\mathrm{normalize}_\beta(\mathit{pol}) = \mathrm{some}\;\rho$,
\[
  \mathrm{match}(\rho, q) \;=\;
  \mathrm{satisfied}(\mathit{pol}, r, \mathcal{E}).
\]
This is not a data-level pairing of two request records: it is a
universally quantified semantic equivalence subsuming principal, action,
and resource scope agreement and the pinned-membership premise of
Section~\ref{sec:problem}.  On the Ranger path it is \emph{discharged} from
three smaller, separately proved premises---an identity/action
correspondence, a resource correspondence, and a checked static-condition
tautology property---via four proved upstream satisfaction lemmas
(\texttt{correspondences\_\allowbreak imply\_\allowbreak
rule\_\allowbreak satisfaction}); on the grant path it is assumed
wholesale.
\end{definition}

\begin{theorem}[Ranger end-to-end preservation;
  \texttt{normalized\_source\_to\_\allowbreak concrete\_\allowbreak
  ranger\_\allowbreak preserves}]
\label{thm:ranger}
Let $\Pi$ be a Cedar policy set, $\beta$ bindings, $\Delta$ a Ranger
service definition, and $C_{\mathrm{Rgr}}$ a concrete policy store.
Suppose
\begin{enumerate}
\item[(i)] $\mathrm{normalize}_\beta(\Pi) = \mathrm{some}\;\mathrm{P}$
  (every policy is admitted, Definition~\ref{def:fragment});
\item[(ii)] the identity/action and resource correspondences hold between
  $(r,\mathcal{E})$ and $q$: for every scope the normalizer accepts,
  subject matching on $q$ coincides with principal equality or entity
  membership of $r$ in $\mathcal{E}$, action names coincide with action
  UIDs, and exact/recursive resource matching coincides with resource
  equality/membership;
\item[(iii)] every admitted policy's condition list is a checked static
  tautology;
\item[(iv)] the bundle checker accepts,
  $\mathtt{checkBundle}(\Delta, \mathit{audit}, \mathrm{P},
  C_{\mathrm{Rgr}}) = \mathsf{true}$: every decision-relevant field of the
  concrete store equals the rule-for-rule compilation of $\mathrm{P}$
  (deny/override structure, items, exceptions, priorities, coalescing);
\item[(v)] the per-request matcher check accepts,
  $\mathtt{checkConcreteRequest}(\Delta, \mathrm{P}, q) = \mathsf{true}$:
  for this $q$, each rule's concrete matcher hit equals its normalized
  match.
\end{enumerate}
Then
$\srcS(r, \mathcal{E}, \Pi) =
  \Mrgr(\Delta, C_{\mathrm{Rgr}}, q)$
with $\mathit{fallbackSupported} = \mathsf{false}$.
\end{theorem}

\noindent\emph{Proof structure.}  Hypotheses (ii)--(iii) discharge
$(r,\mathcal{E}) \approx_\beta q$ (Definition~\ref{def:correspondence});
induction on the policy list transfers the permit and forbid existentials
from Cedar satisfaction to normalized matching, giving
$\srcS(r,\mathcal{E},\Pi) = \ruleS(\mathrm{P}, q)$; a universally
quantified compiler theorem equates $\ruleS$ with the abstract Ranger
semantics for \emph{all} rule sets and requests; and (iv)--(v) transfer the
abstract semantics to the concrete engine fold of
Definition~\ref{def:mranger}, where coalescing, ordering, priorities,
default deny, and forbid-overrides are proved universally and only the
per-request matcher atoms are checked.  Policies carrying registered typed
conditions fall outside hypothesis~(iii) and invoke the generalized variant
(\texttt{normalized\_source\_with\_correspondence\_to\_concrete\_ranger\_%
preserves}), which takes the undecomposed correspondence.

\begin{remark}[What Theorem~\ref{thm:ranger} does and does not quantify]
\label{rem:ranger-shape}
The conclusion is $\srcS(q) = \Mrgr(C_{\mathrm{Rgr}}, q)$: the decision
contract $T$ does not appear in the Ranger chain.  For Ranger,
\ref{eq:model} is therefore established \emph{through} the source: the
target-neutral contract checker independently gives
$\ruleS(\mathrm{P}, q) = T(q)$ on every declared row (\ref{eq:source}),
Theorem~\ref{thm:ranger}'s chain already contains
$\srcS = \ruleS(\mathrm{P}, \cdot)$, and transitivity yields
$\Mrgr(C_{\mathrm{Rgr}}, q) = T(q)$.  For the four
grant targets, \ref{eq:model} is checked directly against $T$
(Theorem~\ref{thm:closure}); E2's shape is per-family, not uniform.
Moreover the universal quantifier over $\Universe$ is not internal to the
theorem: hypothesis~(v) is per-request, and the shipped checker discharges
it by an executable sweep over every declared request, so ``for every
$q \in \Universe$'' holds by exhaustion of a finite check, not by a
mechanized induction over $\Universe$.
\end{remark}

\begin{theorem}[Grant-closure preservation, v2;
  \texttt{closure\_check\_\allowbreak upstream\_\allowbreak preserves}]
\label{thm:closure}
Let $c$ be a v2 closure certificate carrying an admitted Cedar policy set
$\Pi$, bindings $\beta$, a rule list $\mathrm{P}$, declared users, a
privilege map $\pi$, a decision table $D$, and grants $G$.  Suppose
\begin{enumerate}
\item[(i)] $c$ is a v2 certificate (its upstream projection is part of the
  checked claim);
\item[(ii)] the closure checker accepts, $\mathtt{checkClosure}(c) =
  \mathsf{true}$; acceptance conjoins four checks: re-running the proved
  normalizer on $(\Pi, \beta)$ yields exactly $\mathrm{P}$; the contract
  check holds ($D$ has exactly $|U|\,|A|\,|R|$ rows, one per declared
  triple, every rule lies in the declared universe with
  $\vec\kappa = \varepsilon$ and $\mathit{rec} = \mathsf{false}$, and
  every row's decision re-derives under $\ruleS$); every grant names only
  declared users and (securable, privilege) pairs occurring in $D$; and
  every row satisfies the target equality
  $\mathtt{evalGrant}(G, \pi(a_d), \mathit{sec}_d, \mathit{user}_d) =
  T(q_d)$;
\item[(iii)] $d \in D$ is a decision row, $u$ its declared user record,
  and $\pi(a_d) = \mathrm{some}\;p$;
\item[(iv)] $(r,\mathcal{E}) \approx_\beta q_d$
  (Definition~\ref{def:correspondence}), where $q_d$ is the contract
  request of row $d$; in particular $\mathcal{E}$'s memberships equal the
  pinned snapshot's.
\end{enumerate}
Then
$\srcS(r, \mathcal{E}, \Pi) =
 \mathtt{evalGrant}(G, p, \mathit{sec}_d, \mathit{user}_d)$,
where $\mathtt{evalGrant}$ holds iff some grant entry carries privilege
$p$ on $\mathit{sec}_d$ to $\mathit{user}_d$.
\end{theorem}

\noindent\emph{Proof structure.}  The projection check turns the carried
$\mathrm{P}$ into the normalizer's output, so the Ranger path's
normalization-preservation lemma applies unchanged and gives
$\srcS(r,\mathcal{E},\Pi) = \ruleS(\mathrm{P}, q_d)$ under (iv); the
contract check equates $\ruleS(\mathrm{P}, q_d)$ with the recorded row
$T(q_d)$, and the per-row target equality closes the chain to
$\mathtt{evalGrant}$.  Totality of $D$ over $\Universe$ plus the
grants-in-universe guard excludes over-grants: a grant reaching any
non-allowed triple fails the row equality it lands on.  The conclusion is
the \emph{generic} grant evaluation; Corollaries~\ref{cor:pg}--\ref{cor:mdb}
extend it to each formal target model.  V1 certificates (including explicit
action-set grant policies) fail hypothesis~(i) by construction and retain
only the normalized-rule claim $\ruleS(\mathrm{P},q_d) =
\mathtt{evalGrant}(\ldots)$.

The three row-policy theorems share one statement shape.  A conditional
certificate carries rules optionally guarded by a typed row predicate in
disjunctive normal form over column atoms, declared users with pinned
attributes, and a decision table whose rows record an \emph{effect}
$\varepsilon \in \{\Allow, \Deny, \mathrm{Cond}(\varphi)\}$ with $\varphi$
a canonical predicate.  The re-derivation function $\mathrm{srcEffect}$
recomputes each row's effect from the admitted rules: a covering forbid
yields \Deny; an unconditional covering permit yields \Allow; otherwise
the disjunction of the covering conditional predicates, specialized per
user against pinned principal attributes and canonicalized by the proved
normalization (sorting and deduplication preserve row semantics), with
failed specialization failing the certificate closed.  For a row valuation
$v$ (a typed column-to-value assignment), $\sem{\varepsilon}(v)$ is
$\mathsf{true}$, $\mathsf{false}$, or $\varphi(v)$ respectively.

\begin{theorem}[PostgreSQL row-security preservation;
  \texttt{postgres\_rls\_preserves}]
\label{thm:rls}
Let $c$ be a row-security certificate with rules, users, conditional
decisions $D$, installed policy classes $C_{\mathrm{RLS}}$, and a
row-security-enabled table list.  If the checker accepts $c$---for every
row $d \in D$: $\mathrm{srcEffect}$ re-derives exactly $d$'s recorded
effect $\varepsilon_d$; the canonical form of the disjunction of all
policy-class predicates covering $(d.\mathit{user}, d.\mathit{privilege},
d.\mathit{securable})$ equals the canonical predicate of $\varepsilon_d$;
and row security is enabled on $d$'s securable---then for every $d \in D$
with declared user record $u$ and \emph{every row valuation} $v$,
\[
  \sem{\mathrm{srcEffect}(c.\mathit{rules}, u, d.\mathit{action},
    d.\mathit{resource})}(v)
  \;=\;
  \mathrm{evalRls}(C_{\mathrm{RLS}}, d.\mathit{user},
    d.\mathit{privilege}, d.\mathit{securable}, v),
\]
where $\mathrm{evalRls}$ holds iff some permissive policy class covers the
user for that privilege and securable and its predicate holds on $v$.
\end{theorem}

\noindent\emph{Proof structure.}  Target evaluation is proved extensionally
equal to evaluating the covering disjunction; the canonicalization
soundness lemmas let the checker's syntactic comparison of canonical forms
stand in for semantic equality on every row; no induction beyond list
folds is needed.  The same two steps prove
Theorems~\ref{thm:rap} and~\ref{thm:rowfilter}, whose models differ in the
guard.

\begin{theorem}[Snowflake row-access-policy preservation;
  \texttt{snowflake\_rap\_preserves}]
\label{thm:rap}
Same statement shape as Theorem~\ref{thm:rls}, with the target model
$\mathrm{evalRap}$: a row is visible iff (a) some static grant carries the
privilege on the securable to the user---with \texttt{UPDATE} additionally
requiring an effective \texttt{SELECT} grant on the same table, the
service behavior learned from failing live runs---and (b) one of the
user's branches in the securable's row access policy holds on $v$; a user
without a branch sees no rows, so the grant alone never grants.  The
checker additionally requires each governed securable to carry exactly one
row access policy, which is what makes ``the user's branches'' well
defined; a source whose predicates differ by privilege for the same user
and table is refused at admission, because a single attached policy cannot
observe the exercised privilege.
\end{theorem}

\begin{theorem}[Ranger row-filter preservation;
  \texttt{ranger\_row\_filter\_preserves}]
\label{thm:rowfilter}
Same statement shape as Theorem~\ref{thm:rls}, with the target model
$\mathrm{evalRowFilter}$: a row is visible iff (a) some plain access
policy carries the privilege on the securable to the user and (b) either
the user has \emph{no} row filter on that (securable, privilege)---an
absent filter is Ranger's representation of ``every row'', not a
tautological expression---or one of the user's filters holds on $v$.
Filters are keyed by access type, so a user may carry different filters
for \texttt{select} and \texttt{update}.  This is a model-level theorem:
plugin evaluation of the emitted filter expressions is left to the live
differential, exactly as in the static Ranger profile.
\end{theorem}

\begin{theorem}[Symbolic cover-row translation, development;
  \texttt{translate\_preserves}]
\label{thm:symbolic}
Let $E$ be a membership edge list (users and groups into groups),
$\mathrm{P}$ a normalized rule list, $q$ a request, and $\ell$ a leaf
depth.  Suppose
\begin{enumerate}
\item[(i)] $|q.\mathit{resource}| = \ell$ (the request sits exactly at the
  declared leaf depth);
\item[(ii)] $q.\mathit{roles} = []$ (role-free request);
\item[(iii)] every rule is symbolically admitted: condition-free, with
  exact rules exactly at depth $\ell$ and recursive rules strictly above
  it;
\item[(iv)] every rule's resource field names are position-wise a prefix
  of the request's (service-definition field alignment);
\item[(v)] the request's flat group list equals membership saturation over
  $E$: $g \in q.\mathit{groups} \iff g \in
  \mathrm{saturate}(E, q.\mathit{user})$, where the saturation decider is
  proved equal to inductive transitive membership.
\end{enumerate}
Then evaluating the translated symbolic contract---the cover rows obtained
from $\mathrm{P}$, with an \emph{empty} exception set---on $q$'s value
projection equals $\ruleS(\mathrm{P}, q)$.
\end{theorem}

\noindent\emph{Proof structure.}  A per-rule lemma shows an admitted,
field-aligned rule matches $q$ exactly when its translated cover row
applies (with prefix matching on value paths standing in for the pair-list
matcher above leaf depth), while a role-subject rule translates to nothing
and cannot match a role-free request; the permit/forbid existentials then
transfer through the exception-free lattice evaluator.  Hypotheses
(i)--(iv) are \emph{strictly narrower} than the v2 theorems': the
translation drops role-subject rules, covers only the structural lowering
with an empty exception set (the shipped lowering's computed exception
residues are checked by an executable full-universe parity oracle, and the
exception layer is separately proved sound to evaluate via
\texttt{materialize\_iff}), and the certified path submitted here remains
the extensional contract.

\subsection{Composite corollaries on the grant path}
\label{sec:formal-corollaries}

Theorem~\ref{thm:closure} lands on the generic grant evaluation; the
registered composites chain it with each target theorem, under
Theorem~\ref{thm:closure}'s remaining hypotheses and the named target
checker's acceptance (Table~\ref{tab:theorem-map}).

\begin{corollary}[PostgreSQL end-to-end preservation]\label{cor:pg}
If $\mathtt{checkPostgres}$ accepts, then $\srcS(r,\mathcal{E},\Pi)
=\Mpg(C_{\mathrm{PG}},p,\mathit{sec}_d,\mathit{user}_d)$ for every row $d$.
\end{corollary}

\begin{corollary}[Unity Catalog end-to-end preservation]\label{cor:uc}
If $\mathtt{checkUnityCatalog}$ accepts, then $\srcS(r,\mathcal{E},\Pi)$
equals the Unity Catalog model on every decision row.
\end{corollary}

\begin{corollary}[Snowflake end-to-end preservation]\label{cor:sf}
If $\mathtt{checkSnowflake}$ accepts, then $\srcS(r,\mathcal{E},\Pi)$ equals
the Snowflake role model on every decision row.
\end{corollary}

\begin{corollary}[Managed Databricks end-to-end preservation]\label{cor:mdb}
If the managed-Databricks checker accepts, then
$\srcS(r,\mathcal{E},\Pi)$ equals its target model on every decision row.
\end{corollary}

\begin{remark}[What the composites do not license]\label{rem:gaps}
Three boundaries remain outside these corollaries. Contract totality makes
``every row'' exhaustive only over the declared $\Universe$, whose adequacy is
assumed. The grant path also assumes correspondence per row. Finally,
transport from $C_b$ to installed state depends on trusted read-back and E3/E4
observations, while checker execution trusts the Lean compiler/runtime.
\end{remark}

\begin{table}[t]
\caption{Named statements and Lean artifacts. The axiom report registers 17
theorems with no project-specific axioms. ``v2'' includes the admitted Cedar
AST; ``typed'' begins at the predicate representation; v1 proves only
normalized-rule-to-target preservation.}
\label{tab:theorem-map}
\centering
\footnotesize
\setlength{\tabcolsep}{4pt}
\begin{tabular}{@{}p{0.13\columnwidth}p{0.13\columnwidth}p{0.40\columnwidth}p{0.22\columnwidth}@{}}
\toprule
Statement & Certificate & Lean theorem & Location \\
\midrule
Thm.~\ref{thm:ranger} & upstream AST & \texttt{normalized\_source\_to\_concrete\_ranger\_preserves} & \texttt{Composition.lean:217} \\
Thm.~\ref{thm:closure} & v2 & \texttt{closure\_check\_upstream\_preserves} & \texttt{GrantModel.lean:209} \\
Thm.~\ref{thm:rls} & typed & \texttt{postgres\_rls\_\allowbreak preserves} & \texttt{PostgresRlsModel.\allowbreak lean:129} \\
Thm.~\ref{thm:rap} & typed & \texttt{snowflake\_rap\_\allowbreak preserves} & \texttt{SnowflakeRapModel.\allowbreak lean:165} \\
Thm.~\ref{thm:rowfilter} & typed & \texttt{ranger\_row\_filter\_\allowbreak preserves} & \texttt{RangerRowFilterModel.\allowbreak lean:152} \\
Thm.~\ref{thm:symbolic} & development & \texttt{translate\_preserves} & \texttt{SymbolicGrantModel.\allowbreak lean:819} \\
Cor.~\ref{cor:pg} & v2 & \texttt{postgres\_upstream\_preserves} & \texttt{PostgresModel.lean} \\
Cor.~\ref{cor:uc} & v2 & \texttt{unity\_catalog\_upstream\_preserves} & \texttt{UnityCatalogModel.lean} \\
Cor.~\ref{cor:sf} & v2 & \texttt{snowflake\_upstream\_preserves} & \texttt{SnowflakeModel.lean} \\
Cor.~\ref{cor:mdb} & v2 & \texttt{managed\_\allowbreak databricks\_\allowbreak upstream\_\allowbreak preserves} & \texttt{Managed\allowbreak DatabricksModel.\allowbreak lean} \\
\bottomrule
\end{tabular}
\end{table}

\begin{figure*}[t]
\centering
\footnotesize
\setlength{\tabcolsep}{4pt}
\begin{tabular}{@{}p{0.31\textwidth}p{0.34\textwidth}p{0.28\textwidth}@{}}
\toprule
\textbf{(a) Admitted Cedar source} (two of the fixture's four policies) &
\textbf{(b) Normalized rules} $\mathrm{P}$ &
{\raggedright\textbf{(c) Compiled Ranger policies} $C_{\mathrm{Rgr}}$\par} \\
\midrule
{\ttfamily\raggedright
permit(\newline
\hspace*{0.7em}principal in Data::Group::\newline
\hspace*{1.4em}"data-scientists",\newline
\hspace*{0.7em}action ==\newline
\hspace*{1.4em}Data::Action::"read",\newline
\hspace*{0.7em}resource == Data::Path::\newline
\hspace*{1.4em}"/warehouse/curated/sales");\newline
forbid(\newline
\hspace*{0.7em}principal == Data::User::\newline
\hspace*{1.4em}"contractor",\newline
\hspace*{0.7em}action ==\newline
\hspace*{1.4em}Data::Action::"read",\newline
\hspace*{0.7em}resource == Data::Path::\newline
\hspace*{1.4em}"/warehouse/curated/sales");\par}
&
{\raggedright
$\rho_1 = \langle\,\texttt{permit},$\newline
\hspace*{1.4em}$\mathrm{group}(\text{data-scientists}),$\newline
\hspace*{1.4em}$\text{read},$\newline
\hspace*{1.4em}$[(\text{path}, \text{/warehouse/curated/sales})],$\newline
\hspace*{1.4em}$\mathit{rec}{=}\mathsf{false},$\newline
\hspace*{1.4em}$\varepsilon\,\rangle$\par
\medskip
$\rho_2 = \langle\,\texttt{forbid},$\newline
\hspace*{1.4em}$\mathrm{user}(\text{contractor}),$\newline
\hspace*{1.4em}$\text{read},$\newline
\hspace*{1.4em}$[(\text{path}, \text{/warehouse/curated/sales})],$\newline
\hspace*{1.4em}$\mathit{rec}{=}\mathsf{false},$\newline
\hspace*{1.4em}$\varepsilon\,\rangle$\par}
&
{\raggedright
$P_1$: allow; \texttt{deny=false}, normal priority; item
\{groups: [data-scientists], accesses: [read], path:
/warehouse/curated/sales\}
\par\medskip
$P_2$: deny; \texttt{deny=true}, \texttt{override=true} (override
priority); item \{users: [contractor], accesses: [read], path:
/warehouse/curated/sales\}\par} \\
\bottomrule
\end{tabular}

\medskip

\begin{tabular}{@{}p{0.46\textwidth}p{0.47\textwidth}@{}}
\toprule
\textbf{(d) Decision contract $T$} (the 5 of 45 rows for action
\emph{read} on \texttt{/warehouse/curated/sales}; the identity snapshot
pins \emph{alice} and \emph{contractor} into \emph{data-scientists}) &
\textbf{(e) The checks that bind each arrow} \\
\midrule
\setlength{\tabcolsep}{2.5pt}%
\begin{tabular}[t]{@{}llll@{}}
user & groups & decision & via \\
\cmidrule(r){1-4}
alice & data-scientists & \Allow & $\rho_1$ permits \\
contractor & data-scientists & \Deny & $\rho_2$ overrides $\rho_1$ \\
operator & operators & \Deny & default deny \\
pipeline & pipeline-services & \Deny & default deny \\
outsider & --- & \Deny & default deny \\
\end{tabular}
&
(a)$\to$(b): checker re-runs the proved normalizer on the carried AST and
requires structural equality with $\mathrm{P}$
(Definition~\ref{def:fragment}).
(b)$\to$(d): $\mathtt{checkContract}$ requires one row per declared
triple and re-derives each decision under $\ruleS$ with the pinned
memberships (\ref{eq:source}).
(b)$\to$(c): $\mathtt{checkBundle}$ matches every decision-relevant field
of the concrete store against the rule-for-rule compilation, and
$\mathtt{checkConcreteRequest}$ checks the matcher atoms per declared
request; Theorem~\ref{thm:ranger} then yields
$\srcS(q) = \Mrgr(C_{\mathrm{Rgr}}, q)$, hence
$\Mrgr(C_{\mathrm{Rgr}}, q) = T(q)$ by (\ref{eq:source})
(Remark~\ref{rem:ranger-shape}).
(c)$\to$platform: the observation gates execute all 45 requests against
the fingerprinted engine and compare canonical read-back with
$C_{\mathrm{Rgr}}$ (\ref{eq:prod}, \ref{eq:state}).  On a grant target
the same $T$ instead lowers extensionally: row~1 becomes membership of
\emph{alice} in one namespaced carrier role for
(\emph{read-privilege}, \emph{securable}), and the four \Deny{} rows
become the absence of any grant path
(Theorem~\ref{thm:closure}, Corollaries~\ref{cor:pg}--\ref{cor:mdb}). \\
\bottomrule
\end{tabular}
\caption{One compilation, end to end, on the repository fixture
\texttt{examples/hdfs}: two of four admitted Cedar policies, their
normalized rules, the compiled Ranger policies, five contract rows, and
the checks that bind each arrow.  The deny lowers to an
override-priority Ranger deny policy, so the forbid survives structurally;
a grant-only target instead enumerates the allowed rows and installs only
those.}
\Description{A five-panel worked example.  Panel a shows two Cedar
policies, a group permit and a user forbid on one path.  Panel b shows the
two normalized rules.  Panel c shows the two compiled Ranger policies,
allow at normal priority and deny at override priority.  Panel d shows
five decision-contract rows with alice allowed and everyone else denied.
Panel e names the checker that binds each arrow between panels.}
\label{fig:worked-example}
\end{figure*}

\section{Target Profiles}\label{sec:targets}

Every result in this paper is scoped to a \emph{target profile}: the
admitted actions, the configuration conditions, the additional access paths
the read-back examines, and the identified evaluator.
Table~\ref{tab:profiles} lists the five static-band profiles. Profile
differences are part of each claim, because a product name alone does not
determine what \ref{eq:model} through \ref{eq:state} range over.

\begin{table*}[t]
\caption{Static-band target profiles. Primary evidence consists of
frozen-protocol runs collected at a recorded clean revision;
\emph{development} evidence for Snowflake and managed Databricks is bound to
one account or workspace, service configuration, and date because the managed
evaluators cannot be pinned.}
\label{tab:profiles}
\centering
\footnotesize
\setlength{\tabcolsep}{4pt}
\begin{tabular}{@{}p{0.10\textwidth}p{0.24\textwidth}p{0.30\textwidth}p{0.16\textwidth}p{0.10\textwidth}@{}}
\toprule
Target & Admitted profile & Access paths examined at read-back & Evaluator identity & Evidence class \\
\midrule
Apache Ranger & structure-preserving ACCESS policies with explicit deny; closed policy store; Hadoop-authorization fallback off & policy fields, deny/exception structure, tags, zones, derived ACLs, audit selection, plugin and runtime state & Ranger 2.7.0 JAR by SHA-256; pinned plugin stack & primary (predecessor protocol) \\
PostgreSQL & \texttt{SELECT}/\texttt{UPDATE} on named tables via namespaced \texttt{NOLOGIN} roles; non-owner, non-superuser login roles; \texttt{PUBLIC} database privileges revoked & role attributes and memberships, table privileges, \texttt{PUBLIC}, ownership, superusers, stale managed roles & pinned PostgreSQL~16 container by digest & primary \\
Unity Catalog & \texttt{SELECT} on named tables; declared non-service users (no group principals: the pinned evaluator cannot realize them); read-only data mount & \texttt{USE CATALOG}, \texttt{USE SCHEMA}, \texttt{SELECT}, principal universe, direct data-path writability & UC OSS 0.5.0 server by digest; Spark connector 0.2.1, pinned Spark/Delta client & primary \\
Snowflake & \texttt{SELECT}/\texttt{UPDATE} on named tables via synthesized account roles; namespaced trial users & database/schema/warehouse usage, role hierarchy and activation, user mapping, ownership, pre-existing grants & service version 10.28.101; one account, region, date & \emph{development} \\
Managed Databricks & \texttt{SELECT} on an exact named table via one account-group role; direct service-principal Assumers; OAuth role activation replaces ambient permissions & direct privilege assignments on managed securables (\texttt{USE CATALOG}, \texttt{USE SCHEMA}, \texttt{SELECT}), account/workspace group assignment, exact Assumers, service-principal universe & AWS workspace, serverless SQL, CLI 1.12.1, Public Preview RBAC; one workspace/\allowbreak account/\allowbreak date & \emph{development} \\
\bottomrule
\end{tabular}
\end{table*}

\paragraph{Apache Ranger}
Ranger assumes a sole-managed policy store and disables Hadoop-authorization
fallback; otherwise an unmatched request reaches native ACLs instead of default
deny. Plugin superusers, the \texttt{\{OWNER\}} macro, and
\texttt{delegate-admin} remain excluded paths because they bypass or can edit
that store. The differential uses a fingerprinted
\texttt{RangerPolicyEngineImpl}; its predecessor protocol supplies the paper's
largest evidence base.

\paragraph{PostgreSQL}
PostgreSQL uses one namespaced \texttt{NOLOGIN} role per table--privilege
pair and distinct non-owner login users. The profile first revokes
\texttt{PUBLIC}'s default database privileges. Effective-privilege probes then
cover memberships, \texttt{PUBLIC}, and superusers, while canonical read-back
also checks role attributes, stale roles, and ownership. Column ACLs remain a
measured blind spot (Section~\ref{sec:limitations}). Reconciliation removes
unexpected state before replaying missing grants, preferring temporary denial
if interrupted.

\paragraph{Unity Catalog OSS with Spark}
The OSS profile is \texttt{SELECT}-only and executes through the pinned
server/Spark/Delta stack. Its model requires explicit table-level assignments,
whereas the product inherits ancestor privileges; E4 therefore excludes
catalog/schema grants that E2 does not model. Ownership and group principals
remain unread, and the data mount must be read-only because catalog grants do
not mediate direct storage access. \texttt{UPDATE} is excluded by two measured
local-Delta divergences: the vended read credential is physically writable,
while a write-only holder cannot read the transaction log needed to write.
These are negative evidence, not agreement outcomes.

\paragraph{Managed Databricks}
Managed Databricks is a separate target, not an inference from OSS Unity
Catalog. Each positive grant becomes an account-group RBAC role whose direct
Assumers equal the allowed service principals; OAuth
\texttt{assume\_group} replaces ambient permissions. Read-back covers direct
assignments, not effective permissions or all grantees, so ancestor grants and
unmanaged containing groups can escape E4 but are observable by E3 inside
$\Universe$. UPDATE, row filters, masks, ownership, nested Assumers,
interactive activation, and foreign estates remain excluded
~\cite{databricksoauthroles}.

\paragraph{Snowflake}
Snowflake uses namespaced account roles, exact privileges and prerequisites,
user mapping, and secondary-role activation. Development runs corrected two
model assumptions before the reported agreement: even an unqualified
\texttt{UPDATE} was refused without \texttt{SELECT}, and quoted row-policy
arguments were misinterpreted. The admitted model therefore requires read with
update and emits deterministic unquoted aliases; the former is conservative
beyond the registered statement. Future grants remain unread, while bulk
grants and multi-tier roles remain outside the baseline band and appear in the
fragment study. All live results remain development evidence because the
evaluator cannot be pinned.

\section{The Conditional Band: Row-Level Predicates}\label{sec:conditional}

Table grants cannot express tenant isolation, ownership predicates,
entitlement lists, or value caps.  The conditional band therefore changes the
contract codomain: a request resolves to \Allow, \Deny, or one canonical row
predicate.  The admitted language contains conjunction and disjunction over
typed string and integer comparisons, integer order, and literal membership
sets.  A predicate may compare columns with literals or with pinned principal
attributes specialized at compilation.  Conditional forbids and constructs
outside this language fail admission.

The important property is extensional.  The theorems
\nolinkurl{postgres_rls_preserves}, \nolinkurl{snowflake_rap_preserves}, and
\nolinkurl{ranger_row_filter_preserves} state that checker acceptance makes
the source and target model agree for every declared request and every row
valuation, not merely for the rows seeded in an experiment.  The current row
model is two-valued: all measured predicate columns are \texttt{NOT NULL}, and
SQL three-valued logic remains outside the theorem.  Admission also captures
a target-specific semantic limit.  Because one Snowflake table can carry only
one row access policy that cannot inspect the exercised privilege, a source
with different predicates for different privileges on the same user and
table is rejected.

The PostgreSQL primary gate compiles eight row-security policy classes and
checks the visible rows for every declared user under \texttt{SELECT} and
\texttt{UPDATE}~\cite{postgresql16rowsecurity}.  It asserts
\texttt{FORCE ROW LEVEL SECURITY}, detects deletion of an installed policy,
and repairs both that deletion and table-rebuild decay.  The development
Ranger/Hive gate lowers the same fourteen outcomes to row filters and matches
all seven users' \texttt{SELECT} row sets over ten rows.  Its claim is limited
to HiveServer2: the test warehouse is world-readable, so filesystem access
bypasses the plugin.  Hive also exposes a translation hazard that a syntactic
installer would miss.  It accepts an ANSI-rendered double-quoted identifier
but lexes it as a string literal, turning the predicate into a constant false
expression.  The target accepts the policy while enforcing the wrong
meaning; \system therefore renders predicate text per dialect.

The live Snowflake development gate checks seven \texttt{SELECT} row sets and
seven \texttt{UPDATE} outcomes over the same ten rows.  Detaching the row
access policy widens one user's visible set from five rows to ten.  Policy-
reference read-back detects the detachment, and controlled detach-and-replay
restores the accepted outcomes~\cite{snowflakerap}.  These engine runs test
the emitted dialect and product path; they do not enlarge the theorem beyond
the typed, two-valued predicate language.

\section{Decay of Installed Authorization State}\label{sec:decay}

Platforms execute routine lifecycle operations that silently destroy or
re-parent authorization state, and the platform's own interfaces provide no
signal, because the store the operation damaged is the platform's only
record of what should have been there. \system maintains a registry of 14
decay vectors across five target families. A vector is \emph{measured} only
when a gate executes it, records the signal and decision delta, rejects state,
and restores outcomes. Nine qualify; managed results remain development
evidence.

Six PostgreSQL vectors cover drop--recreate, rename--recreate, revoke,
ownership reassignment, row-policy deletion, and row-secured table rebuild.
Object-identity changes lose grants and can leak them onto a renamed object;
row-policy operations preserve table data while losing predicates and flags.
Ownership reassignment changes no decision and is visible only in canonical
state. Every vector is detected and repaired, including residual grants
outside the accepted name.

Three managed vectors show the same mechanism. Snowflake replace and swap
operations move or drop grants with no diagnostic, changing four of eight
decisions before read-back and reconciliation restore them. A future-grant
rule is invisible to table read-back, re-materializes on replacement, and
re-arms after reconciliation---the same standing-rule failure as PostgreSQL
default privileges (Section~\ref{sec:limitations}). Managed Databricks table
recreation preserves the group and prerequisites but drops the direct table
grant, changing one of four decisions before repair. Five registered vectors
remain untested and are not counted.

The managed evaluators themselves moved during the study, and the
committed record captures it. Snowflake moved from baseline 10.28.101 to
10.29.101 and 10.30.101 during nightly reruns, with all eight decisions agreeing
on each recorded night. Re-execution against the contract is what distinguishes
evaluator motion that preserves the profile, while the non-pinnability keeps
the evidence development-class.

The measured pattern supports a design conclusion: request testing and
state read-back are jointly necessary. Decay exists that flips decisions
while identity or role introspection looks healthy (drop-recreate), and decay exists
that flips nothing while only state comparison can see it (ownership
reassignment). A decision contract held outside the platform is what makes
either comparison possible.

A resource-scoped grant differ detects eight of nine vectors, and all nine
when extended with row-policy state. Change detection alone is therefore not
the contribution. Without the decision contract it cannot distinguish
drop--recreate from rename--recreate, though only the latter leaks a grant, and
it ranks decision-neutral ownership reassignment above a decision-changing
revoke by delta size. \framework adds closed-scope detection plus the contract
that interprets and repairs the delta.

\section{Evaluation}\label{sec:eval}

\subsection{Protocol and evidence classes}\label{sec:eval-protocol}

Claims, metrics, exclusions, and result schemas are frozen in committed
protocols before primary collection, and every result carries one of three
classes. Frozen-protocol runs are \emph{primary} only when collected from a
recorded clean revision against a pinnable evaluator; runners reject dirty trees. Ranger uses
its separately frozen predecessor profile. \emph{Development} covers evolving
analyses and non-pinnable managed evaluators, which a clean recollection cannot
promote; \emph{offline} executes no target. Target outcomes are never pooled
across classes, and secondary analyses that combine frozen and development
cases state both composition and class. After the read-back defect described
in Section~\ref{sec:limitations}, PostgreSQL was recollected at a clean revision
with unchanged outcomes and committed receipts.

The evaluation asks four questions. \textbf{RQ1}: do the verified checkers
accept faithful artifacts and reject corrupted ones? \textbf{RQ2}: do
identified production evaluators return the contract's decision for every
executed declared request? \textbf{RQ3}: are injected drift and lifecycle
decay detected, and does reconciliation restore accepted outcomes?
\textbf{RQ4}: what do enumeration and checking cost as the universe grows?
Table~\ref{tab:results} summarizes the results by target.

\begin{table*}[t]
\caption{Results by target. Denominators are per profile and are never
combined across rows. Drift and decay rows report registered injections
and measured vectors, not all possible changes.}
\label{tab:results}
\centering
\footnotesize
\setlength{\tabcolsep}{4pt}
\begin{tabular}{@{}p{0.11\textwidth}p{0.24\textwidth}p{0.21\textwidth}p{0.24\textwidth}p{0.10\textwidth}@{}}
\toprule
Target & Certification (RQ1) & Production agreement (RQ2) & Drift, decay, reconciliation (RQ3) & Class \\
\midrule
Ranger (static) & model decides 587/874 pinned upstream cases, 0 divergences, 287 audited exclusions; 157/157 injected faults detected, 8/8 controls accepted & 122{,}880/122{,}880 generated requests over 960 stores; 1{,}170-request bounded-exhaustive suite; 4/4 shared fixture & clean-state deployments reproduce outcomes with fresh attestations & primary (recollected) \\
PostgreSQL (static) & checker accepts 8-row contract; 3/3 corrupted certificates rejected & 8/8 SQL decisions under non-owner logins & injected membership, \texttt{DELETE} grant, stale role: detected, reconciled, idempotent reapply; 4/4 static decay vectors detected and repaired & primary \\
Unity Catalog (static) & checker accepts 4-row contract; 3/3 corrupted certificates rejected & 4/4 Spark \texttt{SELECT} decisions; write probe refused & injected outsider privileges detected, removed; two further scans stable & primary \\
Snowflake (static) & checker accepts 8-row contract; registered target-mutant classes rejected & 8/8 live decisions, service 10.28.101 & injected drift repaired; replace and swap each move 4/8 decisions, read-back rejects, 8/8 restored; clean teardown & \emph{development} \\
Managed Databricks (static) & checker accepts 4-row contract; 6/6 overgrant, undergrant, prerequisite, activation, replacement, and missing-assignment mutants rejected & 4/4 live SQL decisions; all four ambient identities denied; exact OAuth role activation & two injected drifts repaired; table rebuild moves 1/4 decisions, read-back rejects, 4/4 restored; exact cleanup & \emph{development} \\
Snowflake hierarchy & two-tier certificate accepted; 5/5 hierarchy mutants rejected & 8/8 live decisions through functional and access roles & rogue role edge detected by edge read-back and differential, repaired; 8/8 restored; exact cleanup & \emph{development} \\
PostgreSQL (conditional) & 8 policy classes accepted; canonicalization proved & per-user visible row sets equal accepted predicates (\texttt{SELECT}, \texttt{UPDATE}) & policy drop and drop-recreate decay detected and repaired; \texttt{FORCE} asserted & primary \\
Ranger row filters & fourteen-outcome plan accepted & 7/7 user row sets over 10 rows (Hive 3.1.3) & dialect and deletion hazards measured; reinstall repairs & \emph{development} \\
Snowflake row policies & fourteen-outcome certificate accepted; 4 mutant classes, privilege-nonuniform source, and update-without-read refused & 7/7 row sets and 7/7 affected-row counts over 10 rows & policy detachment detected via reference read-back; controlled detach-and-replay restores & \emph{development} \\
\bottomrule
\end{tabular}
\end{table*}

\noindent
The italicized \emph{development} labels in the Class column mark evidence
that is not primary production validation.  In particular, the Snowflake live service first
served as model calibration: observed \texttt{UPDATE}-requires-\texttt{SELECT}
behavior corrected the formal model, after which the reported agreement runs
confirmed that calibrated model on the same non-pinnable service.  The rows
therefore establish scoped, account/version/date-bound confirmation rather
than independent validation of a fixed evaluator.

\subsection{Certification and fault detection (RQ1)}\label{sec:eval-faults}

\subsubsection{Model calibration}

The checkers are calibrated before they are trusted. The Lean Ranger model
classifies all 874 pinned upstream regression cases: it decides 587 with
zero Boolean divergences from the production engine and excludes 287 for
audited reasons (173 structurally detected mixed fixtures, 109 script
conditions, 5 unregistered condition classes). Exclusion is a checked
property: an excluded case cannot silently re-enter a claim.

\subsubsection{Registered fault catalog}

The fault-injection study scores 165 cases from 55 mutation operators
across eleven baselines, spanning source projection, decision rows,
coalescing, role and grant expansion, request construction, obligations,
tags, zones, ACL queries, deployment attestations, and live plugin state.
All 157 registered correspondence faults are detected and all 8
semantics-preserving controls are accepted. First detection attributes 4
cases to compile-time admission, 133 to the certificate checks, 8 to the
production differential, and 12 to deployment attestation.

The catalog covers every class in Martin and Xie's policy-level fault model,
but most of this paper's operators lie outside that model
~\cite{martin2007faultmodel}. Table~\ref{tab:mutation-taxonomy} maps all 55
operators by category. The external taxonomy covers policy targets,
conditions, combining order, and rule effects; it does not cover compiler
projections, native target artifacts, production evaluators, read-back, or
attestations. The mapping therefore supports a category audit, not a claim that
the author-defined catalog represents field faults.

\begin{table}[t]
\caption{Coverage of the 55 mutation operators against Martin--Xie. The
machine-readable artifact maps every operator identifier exactly once.}
\label{tab:mutation-taxonomy}
\centering
\footnotesize
\begin{tabular}{@{}p{0.38\columnwidth}rp{0.42\columnwidth}@{}}
\toprule
Class & Operators & Status \\
\midrule
Target predicates/scopes & 10 & direct analogue \\
Rule conditions & 2 & direct analogue \\
Combining/evaluation order & 2 & direct analogue \\
Rule effect or removal & 3 & direct/near analogue \\
Source and request correspondence & 8 & pipeline extension \\
Target materialization & 5 & pipeline extension \\
Non-decision outputs & 5 & pipeline extension \\
Production evaluator/artifact & 2 & pipeline extension \\
Deployment/read-back/attestation & 10 & pipeline extension \\
Semantics-preserving controls & 8 & control, not fault class \\
\bottomrule
\end{tabular}
\end{table}

Uncovered pipeline classes remain important: concurrent multi-writer races,
identity-provider ordering faults, partial rollback, access paths outside both
observation surfaces, and maliciously incomplete read-back. The committed map
names these gaps alongside the single-author-catalog limitation. Classical
mutation adequacy likewise treats a score as relative to its operator set, not
as a field-failure rate~\cite{demillo1978hints,jia2011mutation}.

\subsubsection{Decision criterion and reconciliation}

This subsection separates artifact-correspondence detection from decision
preservation and accounts for every frozen catalog case and added control.
The 157/157 primary result concerns equality to re-derived artifacts, not
decision equivalence. A development re-analysis classifies 93 mutants as
decision-changing (71 on executed requests and 77 within a declared universe)
and 64 as decision-inert. All 93 are already rejected by the primary result,
so 93/93 is an entailed classification, not new detector evidence. Of the 64
inert cases, 27 target registered non-decision dimensions and 37 are
decision-preserving artifacts registered as decision faults. Within the 27,
nine alter an engine's attribution, obligation, or derived-query output; the
other eighteen alter request correspondence, artifact identity, or deployment
attestation without changing an engine output. This is why a correspondence
failure need not be a decision failure even though it still corrupts the
certified record.

The frozen catalog therefore has 72 decision-preserving artifacts (64 inert
cases plus eight controls, Table~\ref{tab:mutation-reconciliation}) and a
37/72 conservative-rejection rate: 51.4\%,
with a one-sided 95\% upper bound of 61.6\%. Its classification remains
development. Because eight controls cover few representation changes, a
registered development extension adds 79 machine-confirmed equivalent role,
grant, membership, and policy refactorings, all accepted. The explicitly
development pooled estimate is then 37/151 = 24.5\% (upper bound 30.9\%).
Sensitivity variants are 37/124 = 29.8\% (upper bound 37.3\%) when only
registered controls and the 37 cases are counted, and 64/151 = 42.4\% (upper
bound 49.4\%) when every inert mutant is treated as spurious.

Operationally, any such correspondence rejection blocks apply until a policy
owner and platform owner inspect the difference and either correct the
source/profile or certify a new representation. Neither laboratory rate is a
deployment incidence rate, and adjudication time is unmeasured.

\begin{table}[t]
\caption{Reconciliation of the mutation and control populations. The frozen
catalog has 165 cases and 72 decision-preserving artifacts.  The explicitly
development secondary analysis adds 79 controls, giving 244 cases and 151
decision-preserving artifacts.}
\label{tab:mutation-reconciliation}
\centering
\footnotesize
\begin{tabular}{@{}lrrr@{}}
\toprule
Registered population & Changing & Inert & Total \\
\midrule
Correspondence faults & 93 & 64 & 157 \\
\quad decision dimension & 93 & 37 & 130 \\
\quad non-decision dimension & 0 & 27 & 27 \\
Catalog controls & 0 & 8 & 8 \\
Development control extension & 0 & 79 & 79 \\
\midrule
Decision-analysis population & 93 & 151 & 244 \\
\bottomrule
\end{tabular}
\end{table}

\subsubsection{Boundary ablation and escape partition}

Two measurements establish that the layers do not subsume one another.
Translation faults are the 127 cases whose registered semantic dimension is
an authorization decision (123) or a decision-derived query (4); the
criterion is a field of the hash-bound catalog and therefore predates the
measurement. With the certificate checks bypassed, the production request
tests detect 42 of the 117 translation faults they can execute; the other
75 pass this boundary. The remaining ten never reach it: four fail admission
and six lack a production-differential arm. Of the 71 all-catalog mutants that
change an executed decision, 68 are translation faults and this boundary
catches 38; the other three arise downstream. Conversely, eight faults first
caught here alter evaluator behavior or production artifacts no certificate
reads, and twelve deployment faults lie after both boundaries.

A hash-reproduced development re-analysis partitions the 75 escapes: 21
certificate-only faults, 3 decision changes inside the declared universe but
outside executed requests, 16 changes outside that universe, 14 changes only
to derived access rows, and 21 changes outside the fixture's observed service
behavior. The first class explains why the certificate boundary is necessary;
19 of the 75 are demonstrable over- or under-grants, so escapes are not
harmless. Specifically, the 21 certificate-only mutations leave deployed state
unchanged yet misstate an executed request; the 3/16 inside/outside split is
relative to the declared universe, and 15 of the outside cases are one group
membership away from entering it. The remaining 14 access-row and 21
service-observable escapes explain why widening the comparison has a cost. The
source-side oracle is independent of the Lean development and agrees with the
production engine on all 3{,}484 validation requests.

The boundary's compared surface is itself a measured design choice. The
primary probe compares the Boolean decision, masking, and row-filter
outputs of each executed request. A registered successor probe
(\emph{development} class) widens the comparison to the derived
per-resource access rows while excluding attribution metadata such as
policy names and identifiers. Under it, detection rises from 42 to 56 of
the 117 executable translation faults; the fourteen additions are exactly the
pre-registered changed access rows. It also flags 14 of 87
semantics-preserving controls, all identity-representation refactorings.
Widening the observed surface therefore trades precision for recall
rather than dominating the primary definition, which detects fewer
translation faults but flags no control.

\subsubsection{Uncertainty and control populations}

Counts are reported at their units of independence, and zero-failure
results carry the interval a zero supports rather than an implied rate of
zero; where a denominator is too small for the interval to inform, we
state the bound once here rather than beside each result. The
small-denominator zero-failure results bound their rates only loosely:
587 decided upstream cases (\(\le\)0.51\%), the 8-decision PostgreSQL and
Snowflake suites (\(\le\)31.2\%), the 4-decision Unity Catalog and managed
Databricks suites (\(\le\)52.7\%), the six primary and three development
decay vectors (\(\le\)39.3\% and \(\le\)63.2\%), and the seven-night
Snowflake conformance record (\(\le\)34.8\%); these are scoped profile
claims, not rate claims, and the bounds say why. The generated differential's 122{,}880 requests derive from 30
generator seeds, so zero disagreements bounds the seed-level disagreement
rate at 9.5\% (one-sided 95\% Clopper--Pearson; 0.31\% at store level).
Of the 122{,}880 generated requests, 3{,}430 are \Allow under the source
policy and 119{,}450 are \Deny, so an under-grant fault is witnessable
only on the allow stratum and an over-grant only on its complement; the
headline denominator should be read with that mix.
Zero misses across 157 registered faults bounds the case-level miss rate at
1.9\%; 47 non-control operators give a 6.2\% operator-level bound. All 87
pooled controls are accepted (upper bounds 3.4\% by case and 7.4\% across 39
operators). The 79-case extension spans 31 operators and seven loci; exhaustive
replay confirms each against the exact document served to the production
engine, and two proposed controls that failed this check were not registered.
Because the controls mix full-pipeline, certificate, and derived-query
surfaces, the pooled result is not one checker's deployment false-positive
rate. Three decision-equivalent materialization-changing probes were excluded
from the correspondence population by their registration, which would be
circular under the decision criterion. Assigning them to the control side
instead gives 3/90 exclusions (3.3\%; upper bound 8.4\%). All enlarged-control
results remain development evidence.

\subsubsection{Released artifact}

The release manifest hash-binds the 55-operator catalog, 165 outcomes,
14-vector decay registry, schemas, and redacted managed receipts. Registered
extensions pin the frozen artifact they analyze. Mutation score excludes
controls and decay coverage excludes unexecuted vectors, preventing either
from inflating the reported result.

\subsection{Production agreement (RQ2)}\label{sec:eval-agreement}

A shared four-row fixture establishes that one contract feeds both
compilation shapes: four users, one \texttt{SELECT} action, one table; one
allow and three denies, one deny produced by a forbid overriding a group
permit. The four grant targets compile it to byte-identical decision
contracts, every target checker accepts its compiled state, and the same four
requests agree through the fingerprinted Ranger engine.

Scale evidence is separate and per target. The Ranger generated
differential executes 122{,}880 requests over 960 generated policy stores
(7{,}126 policies, 30 of 30 seeds) with zero disagreements against the
fingerprinted Ranger 2.7.0 engine, in both the original collection and its
clean-revision recollection, and a 1{,}170-request
bounded-exhaustive suite covers the admitted feature combinations.
PostgreSQL agrees on all eight declared decisions, four users crossed with
\texttt{SELECT} and \texttt{UPDATE} on one table, executed as SQL under
non-owner login roles in a pinned PostgreSQL~16 container. Unity Catalog
agrees on all four declared \texttt{SELECT} decisions through pinned
Spark, and its write probe is refused. Snowflake agrees on all eight
static decisions, eight hierarchy decisions, and fourteen conditional
outcomes against the live service, for one account, region, service version,
and date, and leaves no namespaced object behind after teardown. Managed
Databricks agrees on all four static SELECT decisions in one AWS workspace:
the allowed user's assumed-role token queries successfully, all denied users
are rejected at activation, and every ambient token is denied.

A separate PostgreSQL grant-fragment sweep is \emph{development} validation,
not an enlargement of the primary result.  It installs 43 independently
generated small witnesses in the pinned container, executes all 430 declared
decisions with zero disagreement, and now requires a canonical E4 read after
each installation (43/43 accepted).  Because that run predates a scale-profile
protocol and is a sequence of diagnostic witnesses rather than one larger
estate, we do not relabel it primary.  A committed successor protocol instead
pre-registers separate 200-decision PostgreSQL and OSS Unity Catalog estates,
including E1/E2 acceptance, exhaustive E3, two exact E4 reads, and idempotent
reapply; neither future result is claimed here.

\subsection{Drift, decay, and reconciliation (RQ3)}

Every target's gate injects unauthorized change and requires detection,
repair, and idempotent reapplication. On PostgreSQL, an outsider
membership in a managed role, an extra \texttt{DELETE} grant, and a stale
managed role are rejected by the next read-back, removed by
reconciliation, and a second apply changes nothing. On Unity Catalog,
granting an outsider the catalog, schema, and \texttt{SELECT} privileges
is detected by set comparison over the user inventory and privilege
assignments, removed, and two further scans return the same state. On
Snowflake, injected membership, \texttt{DELETE}, and stale-role drift in
the static profile, a rogue hierarchy edge, and a row-access-policy detachment
in the conditional profile are detected and reconverged against the live
service. On managed Databricks, adding a denied service principal as a rogue
Assumer produces a fresh role token and live SELECT overgrant; exact ruleset
reconciliation removes it and rejects fresh token issuance. Revoking the
role's SELECT produces both canonical undergrant read-back and live denial;
reapplication restores the grant and all four decisions. Dropping and
recreating the table then removes its direct grant, moves one of four
decisions, and is likewise detected and repaired. Snowflake replacement and
swap each move four of eight decisions and are restored after closed
read-back rejection. Across Section~\ref{sec:decay} the measured vectors
are never pooled across classes: the six PostgreSQL vectors are primary
evidence and all six are detected and repaired (zero misses over six
vectors bounds the per-vector miss rate only at 39.3\%, one-sided 95\%
Clopper--Pearson), and the three managed-service vectors are
account/workspace/date-bound development evidence, likewise all
detected and repaired (a three-vector zero supports only a 63.2\%
bound). The ownership vector that request testing cannot see is among
the primary six.

\subsection{Cost (RQ4)}

Enumeration is the pipeline's deliberate expense: every claim ranges over
$\Universe$, so cost grows with $|\Universe|$. On the Ranger path at
10{,}000 source policies (2{,}500 generated Ranger policies, 128 declared
requests), median compile time is 0.96\,s, the Lean check 3.1\,s, and the
end-to-end verification path 8.0\,s at 409\,MiB peak memory. Closure enumeration
for the grant targets is measured separately in a debug-profile build: 200
declared decisions take 115\,ms, and 200{,}000 decisions (500 users, 200
tables, two actions, 305 policies) take 358\,s on one core. The full
sweep is not linear: the medians run
115\,ms \(\to\) 3.5\,s \(\to\) 21.3\,s \(\to\) 144.8\,s \(\to\)
357.7\,s at 200 \(\to\) 5{,}000 \(\to\) 20{,}000 \(\to\) 80{,}000
\(\to\) 200{,}000 decisions.  A log--log fit has exponent 1.3--1.4 while
policy-set size grows with the estate.  Only the final step holds the policy
set fixed; its 2.47\(\times\) time for 2.5\(\times\) as many requests is
consistent with linear request enumeration.
Recomputation at this scale fits the identity-snapshot cadence the
deployment model assumes. A release-build repetition
(\emph{development} class) removes the build-profile caveat without
removing the cost: at 160{,}000 implied decisions the release binary
enumerates the contract in 158\,s, about 1.8 times faster per decision
than debug, so the obstacle to larger universes is the representation,
which emits one row per element of $\Universe$, not the build or the
update strategy.

These measurements establish a \emph{verification-only} envelope, not an
end-to-end operational one.  The largest certified-path observation is
500 principals \(\times\) 200 tables \(\times\) two actions =
200{,}000 contract rows, whose debug compilation takes 358\,s on one core;
thus compilation alone fits a daily cycle at that point.  We did not apply,
reconcile, or execute E3+E4 over a 200{,}000-row estate, and the live
managed-service fixtures do not record warehouse credits, API quota, or
dollar cost.  A governance team must therefore use
\[
 L_{\mathrm{SCIM}}+L_{\mathrm{queue}}+
 t_{\mathrm{compile}}+t_{\mathrm{apply}}\leq L_{\mathrm{join/leave}}
 \quad\text{and}\quad
 t_{\mathrm{compile}}+t_{\mathrm{apply}}+t_{\mathrm{E3/E4}}
 \leq C_{\mathrm{scan}}
\]
as admission conditions for its join/leave objective and scan cadence.
This paper supplies \(t_{\mathrm{compile}}\) up to the dimensions above but
not the other terms, so it supports no claim that a realistic paid-platform
estate is inside that envelope.  At the evaluated live grant-target sizes,
the envelope is only one table, four users and one action for Unity Catalog
and managed Databricks, and one table, four users and two actions for
PostgreSQL and Snowflake.

A successor contract representation is implemented and measured at
\emph{development} class: the canonical post-admission rule set, cover
rows over principal sets and resource containers plus an enumerated
exception set where a forbid intersects a permit, evaluated by a verified
Lean semantics rather than looked up. A registered translation theorem
proves that admitted normalized rules lowered to cover rows preserve
every source decision, but under hypotheses strictly narrower than the
v2 theorems': beyond pinned memberships and field-prefix request
correspondence, it requires role-free requests, condition-free rules, a
uniform resource depth (non-recursive rules exactly at the declared leaf
depth, recursive rules strictly above it), and covers only the
structural lowering with an empty exception set --- the shipped
lowering's computed exception residues are checked by an executable
full-universe parity oracle, not by the theorem. The dual-run oracle
checks the expanded symbolic contract row-for-row against the
extensional one on shared fixtures. On the synthetic single-shape
estate above --- group-structured container grants with one injected
user-level forbid, so cover rows track the group count --- the
container-lowered symbolic contract is 21 rows built
in 9\,ms where the extensional path takes 158\,s; at 8{,}000{,}000
implied decisions, past the extensional sweep's budget, it is 101 rows
in 32\,ms, with recompilation after one membership change measured at
29\,ms. Estates whose grants do not factor into a few cover shapes
would grow the row count toward the exception set's size, and no
survey-derived estate has yet been measured. Two of its
development findings are results about the method itself: an independent
hash-recomputation gate exposed a canonical-serialization defect that
insertion-ordered output had hidden, and dual-running the planned
container-grant remainder rule against the verified evaluator refuted
that rule, under-granting in one case and unsound under two forbids on
one cell, before it shipped. The certified path submitted here remains
the extensional contract. Switchover is gated on registered criteria:
full mutation-harness parity, live container-granularity drift checks,
and survey-derived estate sizes. Switching would also change what the
production boundary asserts, not just what it costs. E3 currently
executes every declared request against the live evaluator; under the
symbolic contract it would execute one probe per cover row, one per
exception row, and a sampled remainder. That is a different and weaker
per-decision claim --- agreement on a probe set that covers the
contract's structure rather than its extension --- and the adequacy of
that probe set is itself one of the registered switchover criteria
rather than a property this paper asserts.

Cedar's verified symbolic compiler (SymCC) provides a sound and complete SMT
encoding of Cedar authorization semantics and is the natural E1-side basis for
this path~\cite{cedarsymcc}.  It could replace exhaustive source enumeration
for well-typed policies and express type-wide scopes.  It does not, by itself,
prove E2 for any native grant model, identify a production target evaluator for
E3, or define canonical target read-back for E4.  In particular, an extensional
grant target still must resolve current group membership into concrete
principals, and future principals or resources require either a symbolic native
mechanism or an in-path policy decision point plus corresponding state
introspection.  Thus SymCC can remove the finite source-universe restriction on
a symbolic path, but not the pinned-membership and target-materialization
restrictions of the submitted grant profiles.

\subsection{Where the admitted fragment sits}\label{sec:eval-fragment}

Two syntactic measurements locate the admitted static fragment relative to
external Cedar corpora. An admissibility classifier applied to the 226
scenarios of the CedarBench corpus at a pinned commit admits none: every
scenario carries policy conditions, and nearly all are type-scoped rather
than entity-scoped~\cite{vatsa2026autocedar}. The same classifier over
Cedar's own integration and fuzz corpus at a pinned commit parses 7{,}622
policy files; reported at the family granularity the artifact records,
it admits 2 of the 30 hand-written policies and 0 of the 7{,}600
fuzzer-generated ones. The hand-written 2/30 is the number that carries
the claim---a fuzzer's low admission rate against any narrow fragment
is near-tautological---and it says the
same thing as CedarBench: the Cedar that application-tier benchmarks
exercise is almost
entirely outside the fragment that data-platform grants can install, so
those benchmarks and this pipeline measure disjoint problems, and neither
number substitutes for the other. These are statements about fragments,
not about quality.

A second, committed analysis gives a concrete trajectory for two planned
extensions.  It classifies the pinned 226 CedarBench scenarios using a fixed
lexical procedure: conditions are split into entity-attribute (109) versus
request-context (117) forms, while actions are split into data-only (55),
application-only (53), mixed (117), and unclassified (1) using the tokens
\texttt{read}, \texttt{write}, \texttt{view}, \texttt{edit},
\texttt{delete}, \texttt{update}, \texttt{export}, and
\texttt{download}.  The named action-set and typed-condition extensions alone
still admit 0/226 because the pinned survey records an unsupported type-wide or
all principal/resource scope in every scenario.  If scope is separately
relaxed, 24/226 form a lexical condition/action candidate pool; 55/226 is the
data-action ceiling even if every condition were supported.  These are
reproducible syntactic estimates, not semantic admission tests: they do not
measure field prevalence, migration effort, or whether a data target exposes
the required attributes and enforcement point.

The infrastructure-as-code study asks a complementary question: where do the
paper's static and conditional bands sit relative to public declarations that
configure data-platform authorization? We pin twelve public repositories
(six operating configurations and six module or vendor examples), parse all
2{,}041 files, and classify 393 grant or row-policy declarations from
Terraform, dbt, Permifrost, and SQL. The classifier resolves literal and
module-local values but never guesses dynamic expressions. Each declaration
is placed in exactly one of six syntactic bands: admitted static,
admitted conditional, drift-relevant lifecycle state, module-parametric,
unresolvable dynamic, or outside the admitted fragment. This is a
shape classification, not evidence that a declaration is correct or that the
selected public repositories represent private deployments.

\begin{table*}[t]
\caption{Two non-additive views of the pinned public IaC corpus. ``Param.''
means module-parametric and ``dynamic'' means unresolved without deployment
values. Counts classify declaration shapes, not correctness or prevalence.}
\label{tab:iac-fragment}
\centering
\footnotesize
\begin{tabular}{@{}lrrrrrrr@{}}
\toprule
View & Decl. & Static & Conditional & Drift & Param. & Dynamic & Outside \\
\midrule
Terraform providers & 123 & 0 & 0 & 1 & 5 & 69 & 48 \\
dbt grants & 19 & 10 & 0 & 1 & 0 & 0 & 8 \\
Permifrost & 217 & 107 & 0 & 0 & 0 & 0 & 110 \\
SQL row policies & 34 & 0 & 34 & 0 & 0 & 0 & 0 \\
\midrule
Operating stratum & 86 & 10 & 10 & 2 & 0 & 26 & 38 \\
Module/example stratum & 307 & 107 & 24 & 0 & 5 & 43 & 128 \\
\bottomrule
\end{tabular}
\end{table*}

Table~\ref{tab:iac-fragment} locates the fragment more precisely than a single
admission rate would, and its concentration must be read with the counts.
All 117 literal static declarations occur in the dbt and
Permifrost families, and the Permifrost 107 all come from one
repository's own unit-test fixture directory
(\texttt{tests/permifrost/specs/}), 48 of them from a single file and 12
from fixtures authored to be malformed; the remaining 10 are ten
\texttt{+grants} keys in one dbt project file. What the static band
shows is therefore that the admitted shapes coincide with the shapes one
grant manager's test suite exercises---not that grant-manager
deployments are dominated by admitted shapes. None of the 123 Terraform
declarations is a literal
static grant after module-local resolution. The SQL family supplies all
conditional declarations: 34 parsed, of which 17 are distinct once the
re-encoding rule the Cedar survey already applies is applied
here too (one file is byte-identical to its migration copy; one
\texttt{pg\_dump} dump re-encodes the same twelve policies). The
artifact's finer predicate-reason labels are substring-matched and
mislabel re-encoded predicates---every entitlement-subquery label in
the corpus is a false positive---so no claim in this paper rests on
them; band placement uses declaration shape only, and places every
\texttt{CREATE POLICY} in the conditional band, including trivially
true predicates. Among the 166 declarations outside the bands, the
largest registered reasons are 75 bulk-object grants (all from the same
fixture directory) and 40 role-hierarchy
uses; separately from those 166, 69 declarations sit in the dynamic
band, unresolved without deployment values. Terraform
primarily exposes parameterization, dynamic construction, and
unsupported authorization surfaces. Because repository selection is
purposeful, the operating and example strata differ sharply, and the
static band is one repository's test suite, these counts
position the admitted fragment but do not estimate ecosystem
prevalence; the mining-IaC literature documents exactly these validity
threats for repository studies of this
shape~\cite{rahman2019seven,saavedra2022glitch}.

The evaluated Cedar policies and target profiles were hand-authored directly
for the diagnostic fixtures.  No installed-grant importer or published-policy
migration path was used, and contemporaneous person-time and iteration counts
were not recorded.  The paper therefore cannot quantify onboarding cost; the
absence of that measurement is missing evidence, not evidence of low cost.
A supported reverse path from installed entitlements to a human-reviewed
draft contract remains future work.

The artifact also packages an upstream substrate: reviewed access
requirements with digest-bound approvals, deterministic extraction and
synthesis repair loops in which typed counterexamples are the only
feedback, and a generator-scaled benchmark corpus with offline replay
gates. Its recorded model runs are development telemetry over
single-author references; they bound engineering iteration and support no
accuracy, convergence, or model-comparison claim. This paper's experiments
begin at supplied Cedar text. Evaluating models that produce such text
requires an independently adjudicated protocol, which remains future work.

\section{Related Work}\label{sec:related}

The mechanisms this paper compiles into descend from the relational
access-control literature. Griffiths and Wade defined \texttt{GRANT}/%
\texttt{REVOKE} semantics for System~R~\cite{griffiths1976authorization},
and Fagin corrected their revocation semantics~\cite{fagin1978authorization},
a reminder that grant-state semantics are subtle enough to get wrong in
print. Our reconciler does not replay revocation histories: it compares
whole canonical state against an external record, and grant options with
their grantor chains are outside every admitted profile. Negative
authorization and multi-policy frameworks introduced the deny-overrides
conflict resolution Cedar inherits~\cite{bertino1999flexible,%
jajodia2001flexible}; role administration descends from
RBAC96~\cite{sandhu1996role} and model-driven refinement from
SecureUML~\cite{lodderstedt2002secureuml}. Every row-level mechanism this
paper compiles into descends from access control by query
modification~\cite{stonebraker1974access}: PostgreSQL row policies,
Snowflake's row-access-policy rewrite, and Ranger row filters are all
Stonebraker--Wong enforcement with modern plumbing. What it means for
such a mechanism to be \emph{correct} has its own lineage---Wang et
al.\ give correctness criteria for fine-grained access control in
relational databases~\cite{wang2007correctness}, and the
Truman/non-Truman distinction of Rizvi et
al.~\cite{rizvi2004fine} is quietly re-derived by this paper's
\Allow/\Deny/row-predicate trichotomy, whose conditional band is
non-Truman by construction: a request outside the accepted predicate
set is refused at admission, never silently narrowed. The conditional
band's theorem---acceptance equates source and target-model outcomes
for every declared request and every row valuation---is a
correctness criterion in that tradition, stated against a mechanized
target model rather than against query-answer semantics. Later
fine-grained disclosure control
at query time---rewriting~\cite{rizvi2004fine}, compliance middleware such
as Qapla~\cite{mehta2017qapla}, and decision-procedure enforcement such as
Blockaid~\cite{zhang2022blockaid}---interposes on the query path, whereas
\framework compiles into and then audits each platform's native enforcement,
the architecture data platforms actually ship through catalogs and
Sentry/Ranger-style plugins~\cite{apachesentry}; Gupta, Patwa, and
Sandhu formalize exactly this multi-layer Hadoop-ecosystem
authorization stack~\cite{gupta2017hadoop},
and our Ranger reference target sits in that stack.

Policy refinement has long related high-level intent to lower-level
enforcement. Leighton and Barbosa verify translations between relational and
XML access-control representations~\cite{leighton2011translation}.
Gupta and Stoller verify a high-level enterprise policy against configurations
of heterogeneous mechanisms, including firewalls, file permissions, and DBMS
access control~\cite{gupta2009enterprise}. Cheminod et al. synthesize,
verify, and propose fixes to credential assignments through paired policy and
implementation models~\cite{cheminod2019refinement}. These systems establish
formal source--implementation relations; \framework adds two independently
falsifiable product boundaries: direct decisions from each running native
evaluator and exact installed-state read-back repeated after deployment.

Formal engine models address the first of those product boundaries without
translating into independent targets. Cedar combines an executable formal
model with differential testing of its Rust engine~\cite{cutler2024cedar,disselkoen2024vgd}. The AWS authorization-engine model
likewise uses conformance testing to calibrate a modular SMT model against one
production engine~\cite{barnett2025aws}. \framework adopts this
model--product separation per target, but its checked object is a source
policy translated into five native authorization states, followed by their
deployed evolution.

Feedback and adaptation address time but not the same preservation question.
SAAF monitors a federated RBAC/ABAC infrastructure and adapts policies or
credentials in response to modeled malicious behavior~\cite{bailey2014saaf}. \framework instead treats the accepted decision
contract and target plan as external intent: later state changes are accepted
only if canonical state and declared decisions still match.

Bauer et al. infer access-control misconfiguration from observed access-log
behavior and propose resolutions~\cite{bauer2011detecting}.  That evidence can
reveal a mismatch between policy and use; \framework instead detects deployed
state divergence from a held, reviewed decision contract, including decay that
does not change any executed decision.  The approaches therefore use distinct
oracles and expose complementary failure classes.

Declarative grant management is the closest operational practice.
Permifrost and pgbedrock hold a hand-written grant specification against a
warehouse or database, diff the current grants, and revoke or replay the
difference~\cite{permifrost,pgbedrock}; Terraform detects drift between its
resource state and cloud reality~\cite{terraform}; GitOps controllers run
the same level-triggered reconciliation continuously. \framework adds the
two capabilities this practice lacks. Its desired state is a decision
contract proved to follow from a reviewed policy, not a hand-written
resource specification, so a wrong specification cannot silently become
the enforced truth; pgbedrock's whole-cluster specification does cover
role attributes, memberships, and object ownership, and Permifrost
carries owners, but both compare \emph{specified resource state} rather
than \emph{derived decisions}, so their state deltas carry no
interpretation against a policy. And on the profiles with primary
evidence its read-back covers unmanaged access
paths---\texttt{PUBLIC} and ownership on PostgreSQL, ownership, the
\texttt{PUBLIC} pseudo-role, role hierarchy, and secondary-role
activation on Snowflake---while neither tool reads row-level policy
state at all. Both deltas are measured rather than
asserted: the baseline study in Section~\ref{sec:decay} runs a differ of
exactly this kind against the decay registry.

Commercial data-governance platforms already compile one policy into
many platforms' native controls at scale: Immuta compiles tag-driven
global policies into Snowflake row-access and masking policies and
Unity Catalog row filters and column masks~\cite{immutadocs}, Privacera
pushes Ranger-derived policies into warehouse-native
controls~\cite{privaceradocs}, and AWS Lake Formation is a first-class
multi-engine grant and data-filter authorization service with its own
union-with-IAM composition semantics~\cite{lakeformationdocs}. These
systems are the deployed existence proof for policy-to-native
compilation---which sharpens, rather than answers, this paper's
question: none of them publishes a mechanized preservation theorem, a
decision contract with closed-state read-back, or a public fault
corpus, and where their composition semantics are documented at all
they include orderings no one would defend as a designed algebra, such
as descending lexicographic policy-name precedence. \framework is not
an alternative to these products; it is the assurance layer their
architecture lacks, demonstrated end to end on five profiles.
Table~\ref{tab:closest-work} makes
these distinctions explicit. The entries report
capabilities and proof boundaries, not overall system quality.

\begin{table*}[t]
\caption{Closest-work capability matrix. ``Formal relation'' includes a
formal policy/configuration or model/implementation relation; ``live
evaluator'' requires observations from a running evaluator; ``closed state''
requires comparison with intended deployed state; ``temporal repair'' means
later rechecking plus corrective action. ``Model'' and ``snapshot'' denote a
reported component that does not span the named boundary end to end.}
\label{tab:closest-work}
\centering
\scriptsize
\setlength{\tabcolsep}{3.3pt}
\begin{tabular}{@{}p{0.20\textwidth}p{0.09\textwidth}p{0.10\textwidth}p{0.10\textwidth}p{0.10\textwidth}p{0.10\textwidth}p{0.10\textwidth}p{0.09\textwidth}@{}}
\toprule
Approach & Policy $\to$ config. & Hetero\-geneous native targets & Formal relation & Live evaluator & Closed state & Temporal repair & Fault corpus \\
\midrule
Leighton--Barbosa~\cite{leighton2011translation} & yes & formal repr. & yes & no & no & no & no \\
Gupta--Stoller~\cite{gupta2009enterprise} & verify & yes & yes & no & snapshot & no & no \\
Cheminod et al.~\cite{cheminod2019refinement} & yes & system model & yes & no & modeled config. & one-shot fix & no \\
Cedar/AWS engine models~\cite{disselkoen2024vgd,barnett2025aws} & no & one engine & yes & yes & no & no & no \\
SAAF~\cite{bailey2014saaf} & adapt & federation & behavior model & yes & asset feedback & yes & no \\
Permifrost / pgbedrock~\cite{permifrost,pgbedrock} & grant spec & per-tool target & no & no & specified roles, memberships, owners, grants & repeated & no \\
Terraform drift~\cite{terraform} & resource spec & many providers & no & no & managed resources & plan/apply & no \\
Commercial policy compilers (Immuta, Privacera, Lake Formation)~\cite{immutadocs,privaceradocs,lakeformationdocs} & yes & many native targets & no & no & product-internal & product-defined & no \\
\framework (this work) & yes & five profiles (three primary; four of five single-table, Table~\ref{tab:results}) & mechanized validators & yes & exact & repeated & 165 mutations + 14 decay \\
\bottomrule
\end{tabular}
\end{table*}

In compiler-verification terms, our Lean components are verified validators:
acceptance implies semantic preservation for the artifacts of one run~\cite{leroy2009compcert,pnueli1998translation}. Differential testing~\cite{mckeeman1998differential} and mutation analysis~\cite{demillo1978hints,jia2011mutation,martin2007faultmodel} measure the
boundaries the theorems do not reach; XACML request generation provides a
policy-specific testing precedent~\cite{bertolino2012xacml}. Policy-analysis
systems such as
Margrave, XACML-to-SMT analysis, and Zelkova reason within one policy
language~\cite{fisler2005margrave,turkmen2015xacml,backes2018zelkova}.
Quacky additionally quantifies relative permissiveness across AWS, Azure, and
GCP policies, but still analyzes policies rather than a source-to-installed
native-state translation~\cite{eiers2022quacky}.
Zanzibar centralizes authorization behind one service~\cite{pang2019zanzibar},
PERM replaces the policy layer~\cite{luo2025perm}, and policy engines such
as OPA obtain one reviewable policy by interposing a decision
point~\cite{opa}. Interposition cannot mediate a data platform's internal
evaluation---no proxy sits between a Snowflake session and Snowflake's own
row-access-policy evaluator---so for data platforms the architectural
choice is between interposing where one can and compiling into the
native state, and the commercial compilers above and \framework both
take the second path; what \framework adds to that path is the
audited, mechanized preservation relation.

A separate line uses language models to produce policies from natural
language~\cite{lawal2024nlacp,vatsa2025synthesizing,wessner2026nlac},
including verifier-guided Cedar synthesis against a reviewed
specification~\cite{vatsa2026autocedar}. That work addresses how policy
text comes to exist; this paper addresses what happens after it exists.
The fragment measurements of Section~\ref{sec:eval-fragment} indicate that
the two problems currently occupy disjoint Cedar fragments.

\section{Limitations}\label{sec:limitations}

\paragraph{Scope of the universe and models}
Every guarantee ranges over the declared universe: a user, action, or
resource added after compilation---and equally an existing user whose group
membership changed, since memberships are pinned at compile time
(Section~\ref{sec:problem})---is outside every equality until
recompilation, and the scan cadence bounds the exposure window. The
operational corollary is that on the four grant targets every directory
group change requires a recompile and reapply, so the binding cadence
for those profiles is the identity system's join/leave latency, not
merely the scan interval; for an estate under SCIM synchronization that
latency is the dominant operational parameter. Each
formal target model covers the access paths in Table~\ref{tab:profiles},
not every path in the product; an access path absent from both the model
and the read-back would escape the profile's claim. For PostgreSQL we
measured six such paths (\emph{development} class, one PostgreSQL 16.14
container): membership in \texttt{pg\_read\_all\_data}, column-level ACLs,
\texttt{ALTER DEFAULT PRIVILEGES} composed with drop-recreate, PG16
per-membership \texttt{inherit\_option}, \texttt{BYPASSRLS} under the
row-security profile, and grants installed by a second grantor all escape
the canonical read-back, and each changes a declared decision in at least
one measured variant; column ACLs are the sharpest case, since the
declared universe's own \texttt{count(*)} probe succeeds on a
single-column grant that no table-grant listing reports. The per-request
differential catches every one of these inside the declared universe, but
only per scan, and an effect reachable only outside the certified request
set, for example via \texttt{SET ROLE}, is caught by neither. Two
compositions are reconciler limits rather than detection gaps: a
default-privilege grant survives reconciliation, which repairs the
collateral loss, reports closed, and leaves the recreated table born
granted, re-arming on every later recreate; and a second grantor's grant
is removed by neither the operator's \texttt{REVOKE} nor \texttt{DROP
OWNED BY}, so the closed loop does not converge on it. As evaluated these
are declared unread paths of the PostgreSQL profile; closing them means
reading \texttt{pg\_default\_acl}, \texttt{pg\_attribute.attacl}, and
\texttt{pg\_auth\_members.inherit\_option} in the canonical read-back.
The Snowflake measurement of Section~\ref{sec:decay} shows the
default-privilege composition is not PostgreSQL-specific: future grants
are the same standing-rule mechanism, are likewise unread by the
certified read-back, and closing them means issuing
\texttt{SHOW FUTURE GRANTS IN SCHEMA} and \texttt{TO ROLE}.

\paragraph{Detector fidelity}
The canonical read-back is trusted, not verified, and the project's own
probes found it partially inert. The ambient-path study above also
measured a harness defect, X8-D1 (\emph{high} severity in the committed
artifact): the shipped PostgreSQL closed-state read-back drove its
per-role loop through a container-attached stdin that the first
iteration drained, so the loop body executed exactly once and only the
first plan role's attributes, privileges, and grant surface were
checked; three \texttt{PUBLIC}-privilege assertions additionally
discarded their results inside a conditional. Both defects were present
at the original primary-collection revision. Control injections against
the second plan role confirm the reduced coverage was real: a
\texttt{DELETE} grant and a \texttt{CREATEROLE} attribute on that role
passed the shipped read-back and are rejected by the corrected one. No
recorded outcome is falsified---the recorded drift injections targeted
the covered role---but the coverage the previous paragraphs describe
did not all execute at that revision. After the fix (which also closed
two further instances of the same defect class in the decay gate's own
read-back and a sweep teardown), the full PostgreSQL suite was
recollected at a clean post-fix revision with every counted outcome
identical, and the recollection manifest and receipts are committed.
The episode is itself evidence for this section's premise: read-back
infidelity is invisible to the party that trusts the read-back, and
only an independent probe of the detector caught it.  The successor protocol
therefore registers a detector-fidelity self-test: after a clean apply, it
mutates the second managed PostgreSQL role's attribute and privilege, requires
the canonical scan to reject, rolls both changes back, and requires exact
clean state.  This targets the X8-D1 first-role-only failure class rather than
assuming the production drift fixtures happen to exercise every detector.

\paragraph{Source-representation boundary}
The static theorems for both lowering shapes now begin at the admitted
upstream Cedar AST, a restricted source representation rather than
compiler-generated normalized rules. They do not
prove that the Rust parser translated reviewed Cedar text into that AST, and
they assume the stated correspondence between Cedar requests/entities and
contract requests. Hashes bind the text and certificate, and parser/projection
mutants exercise the conversion, but the JSON decoder and text-to-AST boundary
remain trusted. The conditional-band theorems still begin at the typed
predicate representation. V1 grant certificates, including the explicit
action-set profile, deliberately cannot invoke the stronger v2 theorem.

\paragraph{Largest unverified premise}
For four of the five targets, the composite grant-path corollaries assume the
request/entity correspondence \((r,\mathcal{E})\approx_\beta q\) wholesale.
This is the largest unverified premise in the mechanized chain: the empirical
E3 differential checks instances but does not prove that principal, action,
and resource encoders preserve correspondence for all declared requests.  A
discharge plan is to factor the premise into those three lemmas, as the Ranger
path already does for its request projection, prove the finite mappings in
Lean, and register independent encoder fixtures before allowing a profile to
omit the premise.  Until then, target receipts attest checker acceptance only
subject to the stated correspondence.

\paragraph{Production validity}
Request tests cover declared requests against identified evaluators.
PostgreSQL evidence uses a pinned container, not a production workload.
Unity Catalog evidence covers OSS 0.5.0 with a specific Spark and Delta
path and does not transfer to managed Databricks by API similarity; the managed
profile has its own checker and workspace evidence. Snowflake evidence is
bound to one account, region, service version, and date. Managed Databricks
evidence is bound to one workspace/account/date and a Public Preview RBAC and
OAuth surface, and covers only exact-table SELECT with direct
service-principal Assumers. Their baseline suites were recollected from one
clean frozen-v2 revision; the three lifecycle extensions were collected
during development. All remain \emph{development} evidence and require
periodic recalibration because their evaluators cannot be pinned. Since
August 18, 2026 the two managed gates are re-executed nightly against the
live services with the observed service identity recorded, eight
Snowflake and four managed Databricks decisions per full night. The
committed record through August 25 spans seven recorded nights over an
eight-night window with zero conformance failures: one night is
unrecorded because the runner host was offline, and one Databricks
night is recorded as authentication unavailability rather than as a
result. Across the record the Snowflake service identity moved from
10.29.101 to 10.30.101 --- already one version past the 10.28.101 the
development suites pin --- with every recorded gate passing
(Section~\ref{sec:decay}). The nightly record bounds the staleness of
the managed evidence at one day without changing its class.

\paragraph{Workloads and baselines}
The multi-target fixtures are small and diagnostic. The project-authored
workloads are not samples of practitioner policy distributions, and no
comparable public multi-target implementation was available to execute under
the benchmark. The closest-work matrix therefore compares reported
capabilities rather than detection rates or cost. Ranger's large-scale
differential was recollected at a clean revision, but under the
predecessor's frozen profile: the profile is not re-registered under the
successor protocol and its generation matrix is unchanged, so the
recollection refreshes provenance, not coverage. The
twelve public IaC repositories were selected purposively across tool families;
their declaration counts position fragment boundaries and are not prevalence
estimates.

\paragraph{Operational coexistence}
The exact equalities of \ref{eq:model} and \ref{eq:state} are deliberately
intolerant of out-of-band change, and that intolerance has an operational
edge: an emergency grant issued by an on-call operator is, to the
read-back, an unexpected privilege, and the next reconciliation removes it.
As evaluated, the pipeline therefore cannot coexist with out-of-band
break-glass workflows.  A certified amendment design would name the parent
contract digest, exact principal/action/resource gains, approver, issue time,
expiry, maximum duration, and target namespaces.  E1 and E2 would check the
base-plus-amendment contract, E3 would probe its added requests, E4 would
compare the combined plan, and expiry would force reconciliation back to the
parent contract.  No such amendment format or expiry gate is implemented.

A second possible mode would scope E4 to generated namespaces.  E1 and E2
would be unchanged, E4 would require exactness only for managed objects and
report other state without pruning it, and E3 would still execute every
declared user because unmanaged roles or grants can change their decisions.
This mode could coexist with dbt-managed grants and human-managed
infrastructure roles, but it would weaken the claim from whole-profile closed
state to managed-namespace exactness; it is not evaluated.  Reconciliation
duration and the number or duration of temporary denials after interruption
are likewise unmeasured, so the paper supplies neither a blast-radius number
nor a paid-platform coexistence-cost claim. The reconciler also ships without the mature affordances of
configuration-management practice---dry-run plans, human review before
apply, scoped pruning, sync windows, and any scheduler: scanning and
reconciliation are one-shot CLI invocations, so every exposure window
this paper bounds by ``scan cadence'' is bounded by whatever cadence an
operator configures externally, and the cost measurements of
Section~\ref{sec:eval} show a snapshot-interval cadence is affordable,
not that one is enforced---and it prefers temporary denial to an
over-grant if interrupted, a security-correct choice whose availability
cost on a data platform is unmeasured.

\paragraph{What the artifacts attest}
A primary receipt binds a source revision, evaluator digest, target profile,
declared universe, result, and evidence protocol.  It remains evidence for
that exact configuration and becomes stale when the source, identity snapshot,
profile, evaluator, or installed state changes.  A Snowflake or managed
Databricks development receipt additionally binds the redacted
account/workspace/region configuration, service identity, date, exact
requests, and plan hashes.  Service re-versioning, workspace or account
configuration changes, identity changes, plan changes, or later state changes
invalidate its use as current evidence; a passing nightly gate is a dated
observation, not a certificate of future behavior.  An offline artifact
attests only internal consistency and provenance and makes no claim about a
running platform.
The current nightly runner records pass/fail and service identity only.  A red
run does not itself block deployment or invoke reconciliation; external CI may
alert an operator, but no response controller is implemented.  The nightly
record is therefore evidentiary rather than an operational safety mechanism.

\subsection{Operator trial protocol}
No external operator has completed the packaged trial, so the paper makes no
usability, adoption, or operational-benefit claim.  The frozen,
recruitment-ready protocol admits a non-contributor who can operate documented
CI or container tasks but does not develop authorization compilers.  Using
only the published PostgreSQL or Unity Catalog quick-trial instructions, the
participant must identify a profile limitation, run the gate, interpret
decision agreement, locate the plan/certificate/receipt, identify and repair
injected drift, and confirm cleanup.  The result records task outcomes,
elapsed time, requested assistance, evidence-artifact count, cleanup, and
unsafe actions.  Zero participants have completed it.  One completion would
remove only the blanket \emph{unmeasured} label; population-level usability,
time-saving, change-failure, or repair-time claims require a separately
powered protocol.

\section{Conclusion}\label{sec:conclusion}

Authorization compilation is correct only when the source, generated model,
running evaluator, and deployed state continue to agree.  \framework makes
those obligations explicit around one finite decision contract.  In
\system, Lean-verified validators establish the source and target-model
relations for both structural and grant-closure lowering, while production
differentials and canonical read-back test the two boundaries that proofs do
not reach.  The row-predicate extension applies the same organization to a
conditional result quantified over all row valuations, rather than only to
Boolean table access.

The experiments support a scoped conclusion: the four boundaries form a
division of labor.  Ranger agrees on 122{,}880 generated requests under its
frozen profile.  The primary mutation study rejects all 157 registered
corrupted artifacts under the correspondence criterion.  A development
re-analysis classifies 93 as decision-changing; their 93/93 rejection is
entailed by 157/157, while 37 decision-inert rejections quantify the
conservative cost of artifact correspondence.  PostgreSQL and OSS Unity Catalog provide primary evidence for
their admitted profiles.  Snowflake and managed Databricks provide separate,
non-pinnable development evidence.  Six primary PostgreSQL decay vectors and
three managed-service development vectors are detected and repaired,
including an ownership change observable only through canonical state.

The result is not unrestricted Cedar support or a proof of an entire data
platform.  Every guarantee is bounded by a finite universe, a named target
profile, and the fidelity of the production observations.  The most important
next steps are an independent operator trial and certified expiring
amendments, followed by scoped-namespace coexistence, validation of symbolic
contracts on survey-derived estates, closure of the source-parser and
three-valued-row boundaries, and execution of the five registered but untested
decay vectors.  External-operator evidence remains required before making any
usability, adoption, or operational-benefit claim.

\section*{Data availability}
The implementation, Lean development, frozen protocols, and cited artifacts
are distributed together in the project repository.
They include the 165-case mutation catalog, its taxonomy map and
reconciliation artifact, the control extension,
14-vector decay registry, Ranger differential corpora, PostgreSQL recollection
receipts, managed-service conformance record, scale measurements, and backend
axiom report, plus the deterministic CedarBench extension-coverage analysis.
Release manifests hash-bind results to their collection
revisions.  Local gates are re-runnable against digest-pinned evaluators;
managed-service gates additionally require credentials for the reader's own
accounts.

\bibliographystyle{ACM-Reference-Format}
\bibliography{references}

\end{document}